\documentclass[sigconf]{cidr-2027}

\makeatletter
\renewcommand{\@copyrightpermission}{%
  \ifcase\acm@copyrightmode\relax
  \or
}
\makeatother

\usepackage{longtable}
\usepackage{tabularx}
\usepackage{xspace}
\usepackage{xcolor}
\usepackage{enumitem}
\usepackage{soul}
\usepackage{newfloat}
\usepackage{cleveref}
\usepackage{multirow}
\usepackage{colortbl}

\usepackage{float}
\usepackage{amsmath}

\usepackage{booktabs}
\usepackage{graphicx}
\usepackage{subcaption}

\usepackage{algorithm}
\usepackage[noEnd=true, indLines=true]{algpseudocodex}
\usepackage{fancyvrb}
\usepackage{adjustbox}

\makeatletter
\newcommand{\definename}[3]{%
  \newcommand#1{%
    \if\@usedonce{#1}#2\else#2\fi
    \write\@auxout{\string\@isusedonce{\string#1}}%
    \gdef#1{%
      #3\write\@auxout{\string\@isusedtwice{\string#1}}%
      \gdef#1{#3}%
    }%
  }%
  \expandafter\newif\csname ifonce\string#1\endcsname
}
\def\@usedonce#1{TT\fi\csname ifonce\string#1\endcsname}
\def\@isusedonce#1{\global\csname once\string#1true\endcsname}
\def\@isusedtwice#1{\global\csname once\string#1false\endcsname}
\makeatother

\definename{\massph}{$^*$}{,}
\definename{\massam}{$^*$}{}
\definename{\nyuadam}{$^+$}{,}
\definename{\nyuadaa}{$^+$}{}
\newcommand{\authorsep}{\quad}

\usepackage[most]{tcolorbox}

\tcbset{
    experimentbox/.style={
        colback=white, %
        colframe=black!0, %
        arc=0mm, %
        coltitle=black, %
        fonttitle=\bfseries, %
        colbacktitle=white, %
        attach boxed title to top left={xshift=5mm, yshift=-\tcboxedtitleheight/2}, %
        boxed title style={boxrule=0.5pt, colframe=black, sharp corners}, %
        before=\par\smallskip\noindent, %
        after=\par\smallskip %
    }
}

\newtcolorbox{expbox}{
enhanced,breakable,
boxrule=0pt,frame hidden,
borderline west={1pt}{0pt}{blue!75!black},
colback=blue!3!white,
sharp corners,boxsep=1pt,left=4pt,right=0pt,top=4pt,bottom=0pt
}

\definecolor{mygreen}{rgb}{0,0.6,0}
\definecolor{mymauve}{rgb}{0.58,0,0.82}

\definecolor{orange}{RGB}{160,64,0}
\definecolor{blue}{RGB}{0,64,160}
\definecolor{red}{RGB}{176,0,48}

\algrenewcommand\algorithmicensure{\textbf{Parameter:}}

\newcommand{\decide}{\texttt{\textcolor{orange}{\textbf{decide}}}\xspace}

\newcommand{\globalkey}{\texttt{\textcolor{orange}{\textbf{scalar}}}\xspace}
\newcommand{\suchthat}{\texttt{\textcolor{orange}{\textbf{such\,that}}}\xspace}
\newcommand{\per}{\texttt{\textcolor{orange}{\textbf{per}}}\xspace}
\newcommand{\by}{\texttt{\textcolor{orange}{\textbf{by}}}\xspace}
\newcommand{\diagnose}{\texttt{\textcolor{orange}{\textbf{diagnose}}}\xspace}

\renewcommand{\over}{\texttt{\textcolor{orange}{\textbf{over}}}\xspace}
\newcommand{\within}{\texttt{\textcolor{orange}{\textbf{within}}}\xspace}
\newcommand{\at}{\texttt{\textcolor{orange}{\textbf{at}}}\xspace}
\newcommand{\when}{\texttt{\textcolor{orange}{\textbf{when}}}\xspace}
\newcommand{\maximize}{\texttt{\textcolor{orange}{\textbf{maximize}}}\xspace}
\newcommand{\minimize}{\texttt{\textcolor{orange}{\textbf{minimize}}}\xspace}
\newcommand{\dqlkw}[1]{\textcolor{orange}{\texttt{\textbf{#1}}}}
\newcommand{\sqlkw}[1]{\textcolor{blue}{\texttt{\textbf{#1}}}}

\makeatletter
\tcbset{arxiv code options/.store in=\arxivcodeoptions,
  listing engine/arxivcode/.code={%
    \def\tcbuselistinglisting{%
      \VerbatimPygments{\PYG}{\PYG}%
      \expandafter\fvset\expandafter{\arxivcodeoptions}%
      \input{code/listing-\thetcblistingcount.tex}%
    }%
  }}
\makeatother

\newtcblisting{deciqlcode}[1][]{
  enhanced,
  listing only,
  listing engine=arxivcode,
  listing file={\jobname-listing-\thetcblistingcount.listing},
  arxiv code options={
    fontsize=\footnotesize,
    breaklines=true,
    commandchars=\\\{\}
  },
  colback=gray!15,
  colframe=gray!15,
  boxrule=0pt,
  arc=2mm,
  left=3pt,
  right=3pt,
  top=1pt,
  bottom=1pt,
  boxsep=0pt,
  before skip=4pt,
  after skip=4pt,
  #1
}

\newcommand{\postgres}{\textsc{PostgreSQL}\xspace}
\newcommand{\decidb}{\textsc{DeciDB}\xspace}
\newcommand{\deciql}{\textsc{DeciQL}\xspace}

\newcommand{\SolveDB}{\textsc{SolveDB}\xspace}

\newcommand{\paql}{\textsc{PaQL}\xspace}
\newcommand{\spaql}{\textsc{sPaQL}\xspace}

\makeatletter
\newcommand{\deql}{{\fontfamily{phv}%
  \fontsize{\dimexpr 0.85\dimexpr\f@size pt\relax\relax}{\f@baselineskip}%
  \selectfont DeQL}\xspace}
\makeatother
\newcommand{\duckdb}{\textsc{DuckDB}\xspace}
\newcommand{\gb}{\textsc{Gurobi}\xspace}
\newcommand{\highs}{\textsc{Highs}\xspace}

\usepackage{tikz}

\newcommand{\eat}[1]{{}}

\usepackage{soul}

\soulregister\ref7
\soulregister\deciql0
\soulregister\globalkey0
\soulregister\decidb0
\soulregister\duckdb0
\soulregister\decide0
\soulregister\when0
\soulregister\per0
\soulregister\gb0
\soulregister\highs0
\soulregister\diagnose0
\soulregister\postgres0
\soulregister\SolveDB0
\soulregister\cite7
\soulregister\texttt1
\soulregister\textbf1
\soulregister\emph1
\soulregister\_0

\usepackage{varwidth}

\DeclareFloatingEnvironment[name=Example, fileext=loe, placement=!htbp]{qexample}
\newtheorem{example}{Example}

\usepackage{listings}   %

\lstdefinestyle{grammar}{
  basicstyle=\ttfamily\footnotesize,
  columns=fullflexible, keepspaces,
  gobble=4,
  morestring={[b]"},                    %
  stringstyle=\color{orange}\bfseries,  %
  showstringspaces=false,
  frame=single, rulecolor=\color{gray!45}, framerule=0.4pt, frameround=tttt,
  framesep=4pt, xleftmargin=4.4pt, xrightmargin=4.4pt,
  aboveskip=0pt, belowskip=0pt
}
\lstnewenvironment{grammar}{\endgraf\medskip\noindent\minipage{\linewidth}\lstset{style=grammar}}{\endminipage\endgraf\medskip}

\newcommand{\sqlkeyword}[1]{\textcolor{blue}{\textbf{\texttt{#1}}}}
\newcommand{\deciqlkeyword}[1]{\textcolor{orange}{\textbf{\texttt{#1}}}}

\usepackage{tikz}
\usetikzlibrary{arrows.meta, positioning, fit, backgrounds, shapes.multipart, shapes.geometric}

\usepackage{fvextra}
\usepackage{upquote}
\input{code/pygments-style}
\begingroup
\catcode`\'=\active
\gdef\PYGZsq{'}
\endgroup
\def\PYGZhy{\mbox{-}}
\usepackage{listings}
\usepackage{xcolor}
\usepackage{booktabs} 
\usepackage{tcolorbox}
\tcbuselibrary{listings, skins}

\begin{document}

\title{DeciDB: In-Database Processing of Decision Queries}
\author[Anh L. Mai, Filip Milisov, Hatim Rehmanjee, Azza Abouzied, Peter J. Haas, Alexandra Meliou]{%
  Anh L.Mai\textsuperscript{*}\authorsep
  Filip Milisov\textsuperscript{*}\authorsep
  Hatim Rehmanjee\textsuperscript{*}\authorsep
  Azza Abouzied\textsuperscript{*}\\
  Peter J. Haas\textsuperscript{\ensuremath{\dagger}}\authorsep\authorsep
  Alexandra Meliou\textsuperscript{\ensuremath{\dagger}}
}
\affiliation[obeypunctuation=true]{%
  \institution{%
    {\hfill\textsuperscript{*}New York University Abu Dhabi\hfill
    \textsuperscript{\ensuremath{\dagger}}University of Massachusetts Amherst\hfill\phantom{i}}\\[-1pt]
    {%
      \hfill\texttt{\{anh.mai,milisov,hatim.rehmanjee,azza\}@nyu.edu}\hfill\hspace{2em}
      \texttt{\{phaas,ameli\}@cs.umass.edu}\hfill\hspace{6em}\phantom{i}}
  }
  \city{}
  \country{}
}

\renewcommand{\shortauthors}{Mai et al.}

\begin{abstract}
We present \decidb, a database system with built-in constrained optimization capability, and its SQL extension, \deciql. The \deciql language allows specification of a wide variety of optimization problems arising both in decision support settings, such as emergency response, and in common data management tasks such as data cleaning. In \decidb, decision variables are treated as first-class relational values, which lets queries express multiple independently-typed decisions together with constraints and objectives over data-defined groups and sequences. Queries compose constrained optimization with relational operators and feed solved results into subsequent SQL processing. This language design generalizes our prior work on package queries and yields optimization queries that are significantly more concise than other language attempts. \decidb's query engine, implemented over DuckDB, optimizes relational computation and mathematical program (MP) processing together. For supported problem classes, relational rewrites compute optimal assignments using relational operations alone, avoiding MP construction and solving. Otherwise, the engine automatically generates the underlying MP, sends it to a backend solver, and maps the solution back to an output relation. An adapter-based architecture lets \decidb target multiple backend solvers and ensures that the generated MP leverages the chosen solver's capabilities. Finally, \decidb provides novel support for explaining optimization-query outcomes and suggesting repairs if needed.
Thus, our initial \decidb prototype is an important step towards democratizing prescriptive analytics and providing a uniform framework for a wide range of data management tasks.
\end{abstract}

\pdfstringdefDisableCommands{\def\textsuperscript#1{}\def\authorsep{, }\def\\{, }}
\hypersetup{pdfauthor={Anh L. Mai, Filip Milisov, Hatim Rehmanjee, Azza Abouzied, Peter J. Haas, Alexandra Meliou}}
\maketitle

\section{Introduction}

Many data-intensive applications ask not only \emph{what the data contains} but also \emph{which actions should be taken}. Solving such problems requires decision variables that have unknown values a priori, constraints that valid value assignments to decision variables must satisfy, and an objective that ranks valid assignments. Together, these requirements form a mathematical program (MP). One class of such problems comprises domain-specific \emph{decision-support} problems (aka ``prescriptive analytics''). These include constrained assignment, subset selection, or resource allocation problems such as the following:

\begin{example}[Disaster-relief allocation] \label{ex:disaster}
Consider a relief agency deciding which supply depots to open and how many units to ship from each depot to each affected region (Figure~\ref{ex:relief}). Opening a depot makes its supply available but incurs a fixed cost. Shipments may use only open depots and must respect each route's capacity and each depot's available stock. Critical regions must receive enough supplies to meet their demand. These decisions are interdependent: opening a depot enables its outgoing shipments, while routes from the same depot compete for limited stock. The agency seeks the allocation with the lowest combined transportation and opening cost. A standard SQL query can evaluate a proposed allocation, but it cannot choose the allocation itself.
\end{example}

Decision problems are not confined to niche, highly specialized applications,
but arise in many common settings. Indeed, many data management problems are fundamentally decision problems. Classic data-manipulation tasks such as data cleaning, entity matching, and data acquisition all require choosing among candidate actions subject to consistency, integrity, or budget constraints. Although these tasks are currently handled by disconnected specialized tools, they can be viewed uniformly as constrained optimization problems such as the following:

\begin{figure}[t]
\centering
\footnotesize
\setlength{\tabcolsep}{3pt}
\begin{tabular}{@{}c@{\hspace{12pt}}c@{}}
\begin{tabular}[t]{ccc}
\toprule
\multicolumn{3}{c}{\textbf{Depots}} \\
\textbf{depotID} & \textbf{stock} & \textbf{opening\_cost} \\
\midrule
D1 & 800 & 12{,}000 \\
D2 & 500 & 8{,}000 \\
\bottomrule
\end{tabular}
&
\begin{tabular}[t]{ccc}
\toprule
\multicolumn{3}{c}{\textbf{Regions}} \\
\textbf{regionID} & \textbf{demand} & \textbf{priority} \\
\midrule
R1 & 450 & critical \\
R2 & 600 & standard \\
\bottomrule
\end{tabular}
\\[4pt]
\multicolumn{2}{c}{%
\begin{tabular}[t]{ccccc}
\toprule
\multicolumn{5}{c}{\textbf{Routes}} \\
\textbf{routeID} & \textbf{depotID} & \textbf{regionID} &
\textbf{capacity} & \textbf{unit\_cost} \\
\midrule
T1 & D1 & R1 & 500 & 4 \\
T2 & D1 & R2 & 350 & 6 \\
T3 & D2 & R2 & 300 & 3 \\
\bottomrule
\end{tabular}
}
\end{tabular}

\begin{deciqlcode}
|\textcolor{blue}{\textbf{select}}| routeID, depotID, regionID, open, ship
|\textcolor{orange}{\textbf{decide per}}| depotID: open BOOL,
       |\textcolor{orange}{\textbf{per}}| routeID: ship INT
|\textcolor{blue}{\textbf{from}}| Depots |\textcolor{blue}{\textbf{join}}| Routes |\textcolor{blue}{\textbf{using}}| (depotID)
|\textcolor{blue}{\textbf{join}}| Regions |\textcolor{blue}{\textbf{using}}| (regionID)
|\textcolor{orange}{\textbf{such that}}|
    ship |\textcolor{blue}{\textbf{between}}| 0 |\textcolor{blue}{\textbf{and}}| capacity * open |\textcolor{blue}{\textbf{and}}|
    |\textcolor{orange}{\textbf{per}}| depotID: sum(ship) |\by| (depotID) <= stock |\textcolor{blue}{\textbf{and}}|
    |\textcolor{orange}{\textbf{when}}| priority = 'critical' |\textcolor{orange}{\textbf{per}}| regionID:
        sum(ship) |\by| (regionID) >= demand
|\textcolor{orange}{\textbf{minimize}}| sum(unit_cost * ship)
       + sum(|\textcolor{orange}{\textbf{per}}| depotID: opening_cost * open);
\end{deciqlcode}

 \begin{tabular}{@{}ccccc@{}}
\toprule
\multicolumn{5}{c}{\textbf{(query output)}} \\
\textbf{routeID} & \textbf{depotID} & \textbf{regionID} &
\textcolor{red}{\textbf{open}} & \textcolor{red}{\textbf{ship}} \\
\midrule
T1 & D1 & R1 & \textcolor{red}{true}  & \textcolor{red}{450} \\
T2 & D1 & R2 & \textcolor{red}{true}  & \textcolor{red}{0} \\
T3 & D2 & R2 & \textcolor{red}{false} & \textcolor{red}{0} \\
\bottomrule
\end{tabular}

\caption{Allocating disaster-relief supplies with decisions scoped to depots and routes. The output relation includes the solved decision columns in red.}
\label{ex:relief}
\vspace{-8pt}
\Description{Disaster-relief shipment allocation query and output.}
\end{figure}

\begin{example}[Pressure-gauge data repair]
\label{ex}
Consider a data engineer repairing pressure readings from gauges monitoring industrial gas containers (Figure~\ref{fig:meter-repair}). Each record reports the pressure, in bar, observed by a pressure gauge at a particular timestamp. Faulty readings may violate the container's pressure limits or exhibit implausibly large changes between consecutive measurements. The engineer writes a decision query that chooses a corrected pressure for each record. Each corrected value must lie between the container's lower and upper pressure limits, and consecutive corrected values from the same pressure gauge must differ by at most a specified amount. These corrections are interdependent: changing one value affects its consistency with both neighboring readings. The objective minimizes the total absolute correction.
\end{example}
\begin{figure}[t]
    \centering
    \footnotesize
    \setlength{\tabcolsep}{2pt}
    \begin{tabular}{@{}c@{\hspace{6pt}}c@{}}
    \begin{tabular}[t]{crrr}
    \toprule
    \multicolumn{4}{c}{\textbf{PressureLimits}}\\
    \textbf{gaugeID} & \textbf{minP} & \textbf{maxP} & \textbf{maxStep}\\
    \midrule
    G1 & 8 & 20 & 2\\
    G2 & 50 & 70 & 3\\
    \bottomrule
    \end{tabular}
    &
    \begin{tabular}[t]{crr}
    \toprule
    \multicolumn{3}{c}{\textbf{Readings}}\\
    \textbf{gaugeID} & \textbf{timestamp} & \textbf{observed}\\
    \midrule
    G1 & 1 & 10\\
    G1 & 2 & 40\\
    G1 & 3 & 11\\
    G1 & 4 & 12\\
    G2 & 1 & 60\\
    G2 & 2 & 61\\
    \bottomrule
    \end{tabular}
    \end{tabular}

    \begin{deciqlcode}
|\sqlkw{select}| gaugeID, timestamp, observed, corrected
|\dqlkw{decide}| corrected REAL
|\sqlkw{from}| Readings |\sqlkw{join}| PressureLimits |\sqlkw{using}| (gaugeID)
|\suchthat|
    corrected |\sqlkw{between}| minP |\sqlkw{and}| maxP |\sqlkw{and}|
    abs(corrected - |\at|(|\dqlkw{previous}|: corrected)
        |\over| (timestamp |\within| gaugeID)) <= maxStep
|\minimize| sum(abs(corrected - observed));
    \end{deciqlcode}

    \smallskip
    \begin{tabular}{crrr}
    \toprule
    \multicolumn{4}{c}{\textbf{(query output)}}\\
    \textbf{gaugeID} & \textbf{timestamp} & \textbf{observed} &
    \textcolor{red}{\textbf{corrected}}\\
    \midrule
    G1 & 1 & 10 & \textcolor{red}{10}\\
    G1 & 2 & 40 & \textcolor{red}{12}\\
    G1 & 3 & 11 & \textcolor{red}{11}\\
    G1 & 4 & 12 & \textcolor{red}{12}\\
    G2 & 1 & 60 & \textcolor{red}{60}\\
    G2 & 2 & 61 & \textcolor{red}{61}\\
    \bottomrule
    \end{tabular}
    \caption{Minimum-cost repair of pressure-gauge readings.
    \texttt{Readings} records observed pressure at each timestamp.
    \texttt{PressureLimits} supplies each gauge's container-pressure bounds
    (\texttt{minP}, \texttt{maxP}) and the maximum allowed absolute change
    between consecutive readings (\texttt{maxStep}). Corrected values are shown in red.}
    \label{fig:meter-repair}
    \vspace{-8pt}
\Description{Pressure sensor repair query and input relations.}
\end{figure}

\textbf{The need for general in-database optimization.}
A standard RDBMS typically does not support specification or processing of optimization queries such as the ones in these examples, so analysts must extract relational data, enumerate the variables, constraints, and objective as an MP in procedural modeling code, invoke an external solver, and translate its solution back into relations. This fragmentation duplicates relational logic and complicates data access control, movement, lineage, optimization, and result interpretation.

The common core across these applications is constrained optimization: relational data determines the available decisions, constraints define valid choices, and an objective ranks them. Expressing these problems requires specifying which entities need decisions, which must satisfy a rule, which tuples contribute to each aggregate, and which ordered positions a constraint references. In Figure~\ref{ex:relief}, the agency makes one opening decision per depot and one shipment decision per route, with stock limits per depot and demand requirements per critical region. In Figure~\ref{fig:meter-repair}, repairing a pressure-gauge reading requires relating its corrected value to the corrected value at the preceding timestamp for the same pressure gauge. Together, these requirements go beyond the package or tuple-subset selection abstractions of many prior in-database approaches: they call for typed decisions across relations and constraints over data-defined entities, groups, and sequences. More general systems such as SolveDB~\cite{solveDB,solveDBplus} support richer decisions and constraints, but treat optimization as a separate solving step rather than a native query-plan operator. This leaves an opportunity to integrate relational execution and MP processing within one query-processing pipeline. What is needed is a database that combines typed decisions and constraints over data-defined groups and sequences with integrated query processing and query-level diagnosis.

\textbf{DeciDB.}
To address this gap,
we present \decidb, a database system with built-in constrained optimization, and its SQL extension, \deciql. Our first design goal is to make decisions first-class relational attributes rather than special-purpose package abstractions or solver-side objects. A decision column holds values to be chosen by the solver, with one typed value for each specified data key. For example, Figure~\ref{ex:relief} declares one Boolean opening decision per distinct \texttt{depotID} and one integer shipment decision per distinct \texttt{routeID}. These decisions remain associated with their keys through joins, and their solved values return as ordinary columns that subsequent SQL queries can use. Queries can therefore combine decisions of different types across relations without losing their connection to the original data. Query-wide decisions, declared with \texttt{\per ()}, represent choices shared across the entire query (Section~\ref{sec:keyed-decisions}).

\deciql lets users specify both the entities to which a constraint applies
and how its expression is constructed. For example, a route-level constraint
may limit its shipment to 110\% of the average across routes serving its
region: each constraint instance applies to one route, while the average is evaluated
across that region. Expressions can also combine
computations at several levels, such as summing each customer's largest
shipment in a depot's region to bound that depot's capacity, without requiring
the user to declare intermediate decision variables and auxiliary constraints.
We call this \emph{nested reduction} (Section~\ref{sec:nested-anr}).

Expressions can also relate decisions at different positions in an ordered
sequence. In Figure~\ref{fig:meter-repair}, the change limit bounds the
difference between consecutive corrected pressure readings from the same
pressure gauge. Here, \texttt{\over{} (timestamp \within{} gaugeID)} orders
readings by timestamp separately for each pressure gauge, and
\texttt{\at(\dqlkw{previous}: corrected)} refers to the corrected pressure
at the preceding position in that gauge's sequence. For example, at timestamp
2 for pressure gauge \texttt{G1}, the constraint requires the
corrected pressures at timestamps 1 and 2 to differ by at most two bar.
We call this \emph{ordered
composition} (Section~\ref{sec:order-dependent}).

Our second design goal is to optimize the relational computation and the MP processing together. The relational plan determines which tuples contribute variables and constraint terms, so the query optimizer can, in principle, consider predicate pushdown, join ordering, and partitioning together with their effects on MP construction and solving costs. To support this joint processing, \decidb integrates constrained optimization into its query-processing pipeline. The current prototype represents constrained optimization as a query-plan operator and applies relational rewrites for supported problem classes; otherwise, it constructs and solves the full MP. Approximation-based implementations are not yet supported. When a relational rewrite applies, the optimizer replaces this operator with relational operators that compute an optimal assignment without constructing an MP or invoking a solver. Otherwise, the executor constructs the MP and invokes the selected solver through a solver adapter. Solver-specific reformulations adapt the MP to the backend\textquotesingle s capabilities, preserving expressions such as \texttt{abs}, \texttt{min}, and \texttt{max} when supported directly and reformulating them using auxiliary variables and constraints otherwise. Together, these components keep optimization within query processing rather than treating the solver as an opaque call after SQL execution. Section~\ref{Architecture} describes this architecture pipeline.

Our third design goal follows from a new database responsibility: explaining optimization outcomes. A syntactically and semantically valid decision query may still be infeasible, unbounded, or too difficult to solve within a time limit. Solver output, however, includes matrix rows, variable indices, and internal objects rather than the query clauses and input tuples that a user recognizes. As \decidb constructs the MP, it records the clause and input tuples from which each solver-level row and variable was generated. It can therefore translate solver internals back into the query, identifying the relevant clauses and tuples and suggesting possible repairs needed to resolve unsuccessful solves. Section~\ref{sec:diagnostics} develops this query-level diagnostic abstraction.

\textbf{Contributions.} Our paper makes the following contributions:
\begin{itemize}[wide,topsep=2pt]
    \item We introduce \deciql, an SQL extension for expressing typed decisions
    and constructing constraint and objective expressions over data-defined
    groups and sequences. The language specifies both where constraints
    apply and how their expressions are constructed, including computations
    over different groups, nested reduction, and ordered composition
    (Section~\ref{sec:language}).
    \item We describe \decidb's implementation over \duckdb, representing
    constrained optimization as a native query-plan operator so that
    relational execution and MP construction can be optimized together,
    with relational rewrites and support for multiple solver backends
    (Section~\ref{Architecture}). On five benchmark queries over TPC-H with up to 204.8M input tuples,
relational rewrites run $19$--$342\times$ faster and use
$2.3$--$218\times$ less peak memory than building the MP and solving it
with \gb (Section~\ref{sec:rewrite-performance}).
    \item We provide query-level diagnosis of infeasible and unbounded optimization problems, tracing solver-level rows and variables back to query clauses and input tuples to explain failures and guide repairs (Section~\ref{sec:diagnostics}).
\end{itemize}
You can download and use \decidb at \url{https://decidb.com}

\section{Related Work}

Our earlier \paql and \spaql languages support package queries by assigning to each input tuple one implicit non-negative integer multiplicity~\cite{PaQL,summarysearch,stosketchrefine}. This syntax is effective for subset and package selection, but cannot directly represent several independently-typed (not necessarily integer-valued) decisions declared over different data keys or a query-wide scalar.
Moreover, constraints are manually specified as a fixed set rather than generating families of constraint instances indexed by the values present in the data (e.g., one instance per depot from a \texttt{\per{} depotID} constraint).

\SolveDB~\cite{solveDB, solveDBplus} moves beyond package-selection queries by allowing relation attributes to hold unknown values and by supporting more general objectives and constraints in SQL. It specifies each constraint with a nested \texttt{select--where--group by} subquery inside the constraint block. Expressing Figure~\ref{ex:relief}'s stock and demand constraints requires separate grouped subqueries for outgoing shipments per depot and incoming shipments per region. This approach is expressive but verbose because every aggregation re-specifies its input and grouping. In contrast, \deciql uses \per to specify the entities to which a constraint applies and \by to specify the group used by each computation within its expression. Across nine comparable \SolveDB examples, \deciql queries are shorter in every case, with a mean word-count ratio of 0.732 (Table~\ref{tab:syntactic-conciseness}, Section~\ref{sec:experiment}).

Finally, \deql~\cite{deql} is the closest comparison to our language\footnote{%
\decidb v0.1.0 was released on \href{https://pypi.org/project/decidb/}{June~3, 2026}; \deql first appeared on arXiv \href{https://arxiv.org/abs/2606.19751}{June~18, 2026}.}
because both support typed decisions and data-generated groups of constraint
instances without subqueries. The languages differ in three respects.
First, our language declares the type and identifying key of each decision column
together, using a more compact declaration than \deql. For example,
Figure~\ref{ex:relief} directly associates opening decisions with depots and
shipment decisions with routes.
Second, \deql uses an SQL query to produce joined tuples augmented with
decision columns and a separate \texttt{DECIDE} statement to express the MP.
Our language combines the relational query, decision declarations, constraints,
and objective in one SQL statement. This integration exposes relational
computation and MP processing to joint optimization, rather than treating
them as separate query stages.
Third, \deql expresses position-based constraints using SQL window
functions such as \texttt{LAG} and \texttt{FIRST\_VALUE}, whereas our language introduces concise, intuitive positional
keywords such as \dqlkw{previous} and \dqlkw{first}.

At the system level, to our knowledge, a \deql implementation is not publicly available at the time of writing. \SolveDB provides a concrete system, but it does not represent optimization as a native logical and physical query operator. Moreover, in \SolveDB, solver selection is part of the query: the user names the solver that evaluates the MP and may additionally specify a solving method~\cite{solveDB,solveDBplus}. In contrast, \decidb represents optimization as a native query operator, allowing the database optimizer to jointly plan relational execution, MP construction, and solver selection while also supporting query-level diagnosis of unsuccessful solves.

More broadly, Gatterbauer's VLDB 2026 tutorial~\cite{Gatterbauer2026AnET} develops a framework for comparing relational languages beyond expressive power, focusing on which structures their notation makes explicit and how it supports reading and revising queries. This perspective also motivates our comparison: we examine how decision declarations, constraint keys, reductions, and ordered expressions expose the structure of an optimization problem.

    \section{The \deciql Language}
    \label{sec:language}
    
    The relief agency in Figure~\ref{ex:relief} must choose which depots to
    open and how much to ship along each route. We first explain how decisions
    are attached to data, then explain how to specify where constraints apply and how to construct
    constraint and objective expressions.
    
    \subsection{Decisions Attached to Data}
    \label{sec:keyed-decisions}
    
    Opening a depot and shipping along a route are different choices: the agency
    needs one Boolean decision for each depot and one integer decision for each
    route. In a programmatic solver interface, the application must create these
    variables, remember which depot or route each represents, and map their solved
    values back to the data. Joining depots with routes adds another bookkeeping
    requirement: several rows may refer to the same depot, but they must all use
    the same opening decision. \deciql states these associations directly:
    \begin{deciqlcode}
    |\dqlkw{decide per}| depotID: open BOOL, |\dqlkw{per}| routeID: ship INT
    \end{deciqlcode}
    Here, \texttt{depotID} and \texttt{routeID} are the \emph{decision keys}. Each row of the query output contains the solved decision values (\texttt{open}, \texttt{ship}) corresponding to the key values for that row.
    
    Whereas the disaster-relief query uses keys to share decisions across joined rows,
    the pressure-gauge repair query in Figure~\ref{fig:meter-repair} needs a separate
    corrected pressure value for each reading. In this example,
    \texttt{gaugeID}, \texttt{timestamp} uniquely identifies each input row, so the
    decision could be declared with \texttt{\per{} gaugeID, timestamp}.
    For conciseness, the query instead writes:
    \begin{deciqlcode}
    |\decide| corrected REAL
    \end{deciqlcode}
    Omitting a decision's
    \per prefix defaults to \texttt{\per{} *}, creating one variable for each
    input row occurrence without requiring an explicit column key.
    
    This row-level default also handles inputs containing repeated tuples
    that must be treated as distinct. An explicit column key would make rows
    with the same key values share a decision; \texttt{\per{} *} instead uses
    tuple identity, $K=\{\mathit{tid}\}$, so even identical rows receive
    separate decision variables. Thus, \texttt{*} denotes row identity, not grouping by
    all attribute values.
    
    At the opposite extreme, a decision may be shared by the entire input
    relation. Returning to relief allocation, if supplies cannot meet
    every region's demand, the agency may seek to minimize the largest regional
    shortfall. It can introduce one common upper bound, constrain each region's
    unmet demand to be no greater than that bound, and minimize the bound.
    The declaration \texttt{\decide{} \per{} (): max\_shortfall INT} creates
    this single query-wide decision. Its empty key ($K=\emptyset$) ensures that
    all regions reference the same bound.  The decide clause has the following syntax:
    
    \begin{grammar}
    decide-clause ::=   "decide" decision-var { "," decision-var }
                        such-that-clause
                        objective-clause
    
    decision-var ::= ["per" decision-key ":"] name decision-type
    
    decision-type ::= "BOOL" | "INT" | "REAL"
    
    decision-key ::= key-list | "(" key-list ")" | "*" | "()"
    
    key-list ::= column-reference { "," column-reference }
    \end{grammar}
    
    The \decide clause is part of an SQL \texttt{SELECT} statement, so a
    decision query can appear in a CTE or subquery; for example, the agency
    can nest the disaster-relief query in Figure~\ref{ex:relief} inside another
    decision query that treats the solved shipment quantities as fixed input
    and assigns trucks to routes while minimizing distribution cost.
    
    \subsection{Constraints and Constraint Keys}
    \label{constraints}
    \label{families}
    
    The \suchthat clause specifies how to \textit{build} constraints that decision values must satisfy, such as the relief agency's stock limits and demand requirements. As an expression builder, it combines multiple \textit{constraint rules}, conjunctively with \sqlkeyword{and}.\footnote{Supporting combinations of conjunction and disjunction (\sqlkeyword{and} and \sqlkeyword{or}) requires a more complex solving strategy; we leave this extension to future work.} Each rule, when evaluated, produces \emph{constraint instances}: symbolic formulas built from the constraint's \textit{body} using column values from the query's relations and references to its declared decision variables. The clause has the following syntax:
    \begin{grammar}
    such-that-clause ::= "such that" constraint-rule 
        { "and" constraint-rule }
    
    constraint-rule ::=
        constraint-body
      | "per" constraint-key ":" constraint-body
      | "when" data-predicate ":" constraint-body
      | "when" data-predicate "per" constraint-key ":" constraint-body
    
    \end{grammar}
    Constraint keys accept the same forms as decision keys.
    
    In its simplest form, a constraint rule generates instances for every row in the query's input relation. For example, the constraint rule in the disaster-relief allocation query of Figure \ref{ex:relief}, which ensures that we do not ship more aid on a route than its capacity, 
    \begin{deciqlcode}
    ship |\sqlkw{between}| 0 |\sqlkw{and}| capacity * open
    \end{deciqlcode}
    \noindent generates the following instances:\footnote{We follow the usual convention that a Boolean variable evaluates to 1 if true and 0 if false when used in a numeric expression.}
    \[
    \begin{aligned}
    0\leq\mathit{ship}_{T1}&\leq500\,\mathit{open}_{D1},\\
    0\leq\mathit{ship}_{T2}&\leq350\,\mathit{open}_{D1},\\
    0\leq\mathit{ship}_{T3}&\leq300\,\mathit{open}_{D2}.
    \end{aligned}
    \]
    
    A rule can specify a \textit{constraint key} to indicate the level at which it applies. Prefixing this rule with \deciqlkeyword{per} \texttt{routeID} makes \texttt{routeID} the constraint key and applies the rule to each distinct route. Without a \deciqlkeyword{per} prefix, the default is \deciqlkeyword{per *}, which applies the rule to each row occurrence of the input relation. Since each row in the input relation represents a distinct route, both forms produce the same three constraint instances. 
    
    Stock limits, however, apply to depots rather than individual routes. A depot's outgoing shipments must collectively respect its stock, even when that depot appears in several joined rows. We express this by setting \texttt{depotID} as the constraint key:
    \begin{deciqlcode}
    |\per| depotID: sum(ship) |\by| (depotID) <= stock
    \end{deciqlcode}
    \noindent This rule produces the following instances for each depot
    \[
    \begin{aligned}
    D1: \mathit{ship}_{T1}+\mathit{ship}_{T2}\leq800,\\
    D2: \mathit{ship}_{T3}\leq500.
    \end{aligned}
    \]
    Depot \texttt{D1}'s two routes contribute to the same shipment total. The rule yields one stock constraint for each depot. The \by keyword specifies which rows are included in each sum: in \texttt{D1}'s constraint, \texttt{sum(ship)} sums the shipments from all rows whose \texttt{depotID} is \texttt{D1}; the constraint for \texttt{D2} uses its corresponding rows. More generally, the rows used by \texttt{sum}, or by any other such ``reducer'', need not be limited by the constraint key and may span the entire current input relation, as discussed in Section~\ref{sec:CObodies}.
    
    One can also apply constraint rules at the level of the entire input relation using \per \texttt{()}. For example, the agency can cap the total transportation cost across all routes:
    \begin{deciqlcode}
    |\per ()|: sum(unit_cost * ship) <= 15000
    \end{deciqlcode}
    \noindent This rule produces the following constraint instance:
    \[
    \begin{aligned}
    4\mathit{ship}_{T1} + 6\mathit{ship}_{T2} + 3\mathit{ship}_{T3} \leq 15000\\
    \end{aligned}
    \]
    
    Constraint rules can be applied selectively.  In the running query, the agency must satisfy demand in critical regions, but is not required to do so in non-critical regions. The following rule uses \when to impose the demand requirement only for critical regions:
    \begin{deciqlcode}
    |\when| priority = 'critical' |\per| regionID:
        sum(ship) |\by| (regionID) >= demand
    \end{deciqlcode}
    \noindent Unlike SQL's \sqlkeyword{where} clause, which filters the entire input relation, \when determines \textit{when} the constraint is applied without removing rows from the input relation. We declaratively express \textit{how to build constraints} over the qualifying rows. As only region R1 is critical, this rule generates this instance $R1: ship_{T1} \geq 450$. Rows for non-critical regions can still contribute to other constraints and the objective.
    
    \subsection{Constraint and Objective Bodies}\label{sec:CObodies}
    Within a constraint rule, the body specifies the relationship that decision values must satisfy. The same expression-building constructs support objective bodies, whose numeric values determine which valid assignments are preferable. An objective clause consists of \minimize or \maximize followed by such a body.
    
    \begin{grammar}
    objective-clause ::=
    ("minimize" | "maximize") objective-body
    
    constraint-body ::= expression /*of boolean type*/
    objective-body ::= expression /*of numeric type*/
    
    expression ::= tuple-expression | reduction | ordered-expression
    | expression ("+" | "-" | "*" | "/") expression
    \end{grammar}
    
    In its simplest form, a body is a \emph{tuple expression}, which combines constants, column values, and possibly decision references available from a single row of the query's input relation. For example, the body of the constraint rule
    \texttt{ship \sqlkw{between} 0 \sqlkw{and} capacity * open}
    is a tuple expression.

    Building constraints from data also requires a policy for missing input
    values. Suppose the agency has not yet recorded a route's capacity, leaving
    \texttt{capacity} as \texttt{NULL}. The data then supplies no numeric upper
    bound for that route. In \deciql, the comparison
    \texttt{ship <= capacity * open} instead evaluates to \texttt{NULL}, and
    the corresponding upper-bound constraint instance is omitted. More
    generally, a constraint instance is skipped whenever its body evaluates to
    \texttt{NULL}. As such, \decidb warns the user with a count of instances
    omitted due to missing stored data.\footnote{As future work, we plan to extend DuckDB’s `ANALYZE` capability, which currently collects statistics for query optimization, to let users inspect the generated MP, including which constraint instances were omitted because of missing input values.}

More complex bodies may contain expressions that \textit{reduce} contributions across multiple rows, \textit{nest} such reductions, or relate values at different positions within an ordered sequence of the data. We will now motivate each expression-building language feature through an example and explain how \deciql expresses it.
    
    \subsubsection{Reduction}
    \label{reducers}
    
    \deciql supports \emph{reduction}, which combines contributions from multiple rows within a group into a single scalar expression:
    \begin{grammar}
    reduction ::=
        ("sum" | "avg" | "min" | "max" | "count") "("
            [ ("when" data-predicate ["per" expression-key]
              | "per" expression-key) ":" ]
            expression ")"
            [ "by" reduction-key ]
    
    reduction-key ::= "(" [key-list] ")"
    \end{grammar}
    Reduction keys are parenthesized column lists, possibly empty.
    
    The postfix \by clause specifies the \emph{reduction key} used to group rows. For example, the stock-limit constraint rule, contains the following reduction: \texttt{sum(ship) \by (depotID)}. This groups the rows of the query's joined input relation by \texttt{depotID} and constructs one expression per distinct depot: $\mathit{ship}_{T1}+\mathit{ship}_{T2}$ for \texttt{D1} and $\mathit{ship}_{T3}$ for \texttt{D2}. The \texttt{sum} reducer adds the shipment contribution from each row within the group. When the contributions depend only on stored data, a reduction computes a numeric value; when they include decision references, it constructs a symbolic scalar expression.
    
    Note that the constraint key does not restrict the scope of reductions within a rule. For example, suppose the agency wishes to ensure that no route carries more than half the total aid flowing through the network, it can do so with the following rule and reduction:
    \begin{deciqlcode}
    |\per| routeID: ship <= 0.5 * sum(ship)
    \end{deciqlcode}
    The omitted reduction key of \texttt{sum(ship)} is equivalent to \texttt{\by ()}; \texttt{sum(ship) \by ()} operates over the entire input relation. Every route-level constraint instance therefore uses the same symbolic network total: $\mathit{ship}_{T1}+\mathit{ship}
    _{T2}+\mathit{ship}_{T3}$. For route \texttt{T1}, this gives the following constraint instance:
    \[\mathit{ship}_{T1}\leq 0.5(\mathit{ship}_{T1}+\mathit{ship}
    _{T2}+\mathit{ship}_{T3})\]
    If we instead designed \deciql so that the constraint key restricts the reduction's scope, this rule would compare each shipment with half of itself, failing to express the intended network-wide requirement.
    
    When a reduction produces expressions for multiple groups, the constraint key and input relation determine which expression is used by each constraint instance. Suppose the agency wishes to limit shipment concentration: no route may carry more than 110\% of the average shipment across routes serving its region. To express this requirement, we need a constraint instance per route, so the constraint key is \texttt{routeID}, and a reduction over all routes serving that route's region. The reduction key is therefore \texttt{regionID}. Although the constraint applies to an individual route, the average includes all routes in its region:
    \begin{deciqlcode}
    |\per| routeID: ship <= 1.1 * (avg(ship) |\by| (regionID))
    \end{deciqlcode}
    
    In our running example~\ref{ex:relief}, route \texttt{T1} serves region \texttt{R1}, while both routes \texttt{T2} and \texttt{T3} serve region \texttt{R2}. The reduction produces one symbolic average per region:
    \[
    \begin{aligned}
    \texttt{R1}:\operatorname{avg}(\mathit{ship}_{T1}),\ \quad 
    \texttt{R2}:\operatorname{avg}(\mathit{ship}_{T2},\mathit{ship}_{T3}).
    \end{aligned}
    \]
    The constraint rule, therefore, generates the following instances:
    \[
    \begin{aligned}
    \texttt{T1}: \mathit{ship}_{T1}&\leq
    1.1*\operatorname{avg}(\mathit{ship}_{T1}),\\\
    \texttt{T2}: \mathit{ship}_{T2}&\leq
    1.1*\operatorname{avg}(\mathit{ship}_{T2},\mathit{ship}_{T3}),\\\
    \texttt{T3}: \mathit{ship}_{T3}&\leq
    1.1*\operatorname{avg}(\mathit{ship}_{T2},\mathit{ship}_{T3}).
    \end{aligned}
    \]
    The input relation associates each route with the regional average used by
    its constraint instance. For example, no row contains the pair
    \texttt{(T1, R2)}, so no instance compares \texttt{T1}'s shipment with
    \texttt{R2}'s average. Section~\ref{sec:construction} explains how
    evaluation records these associations and distinguishes expression instances.
    We also note that the first constraint $\mathit{ship}_{T1} \leq
    1.1*\operatorname{avg}(\mathit{ship}_{T1})$ is always trivially satisfied. Modern solvers are adept at identifying and removing such unnecessary constraints from an MP formulation.
    
    \paragraph{Nested Reduction} Suppose the agency wants to spread shipments more evenly across routes serving each region, avoiding a situation where one route carries much more aid than the others. We can express this preference by minimizing the largest amount by which any route's shipment exceeds its regional average instead of minimizing costs. This objective requires two stages of expression construction, effectively nesting an average reducer within a maximum reducer:
    \label{sec:nested-anr}
    \begin{deciqlcode}
    |\minimize| max(|\per| routeID: ship - (avg(ship) |\by| (regionID)))
    \end{deciqlcode}
    \noindent The inner reduction \texttt{(avg(ship) \by regionID)} produces a symbolic shipment average per region as before. This regional average is then subtracted from each route's shipment.  Here, \texttt{routeID} is the \textit{expression key} for the deviations. Like a constraint key, an \emph{expression key} is specified by \per and identifies the level at which \emph{expression instances} are constructed. \texttt{\per routeID: ship - (avg(ship) \by (regionID))} thus produces the following expression instances for each route:
    \[
    \begin{aligned}
    \texttt{T1}:&\quad
    \mathit{ship}_{T1}-\operatorname{avg}(\mathit{ship}_{T1}),\\
    \texttt{T2}:&\quad
    \mathit{ship}_{T2}
    -\operatorname{avg}({\mathit{ship}_{T2},\mathit{ship}_{T3}}),\\
    \texttt{T3}:&\quad
    \mathit{ship}_{T3}
    -\operatorname{avg}({\mathit{ship}_{T2},\mathit{ship}_{T3}}).
    \end{aligned}
    \]
    \noindent The outer \texttt{max} combines these route-level expressions to identify the largest excess.
    
    Without nesting, we could express the same objective by declaring a query-wide decision, \texttt{\per (): max\_excess REAL}, and bounding each route's excess by it using a constraint rule:
    \begin{deciqlcode}
    |\per| routeID: ship - (avg(ship) |\by| (regionID)) <= max_excess
    \end{deciqlcode}
    Minimizing \texttt{max\_excess} then minimizes the largest excess. Nesting allows us to construct the objective directly, without explicitly naming this intermediate bound and adding a family of constraints to connect it to the route-level expressions. It allows for a more compact and expressive decision query language.
    
    \paragraph{Reduction Scope} A reducer's \by key, the reduction key, selects its contributing rows, defining its \emph{reduction scope}, within which nested reducers operate. Constraint and expression keys introduced by \per, however, control instance construction without filtering rows. Note that unlike \per, \when does filter the rows available to its body and any nested reducers.
    
    \subsubsection{Ordered Expressions}
    \label{sec}
    \label{sec:order-dependent}
    Some constraints relate values at different positions in a sequence. In the pressure-gauge repair example, the corrected pressure at a timestamp must stay close to that of the preceding reading from the same pressure gauge. Other constraints may combine values across several consecutive readings. Building these expressions requires identifying both the sequence to which a row belongs and the positions whose values are needed.
    
    \deciql supports \emph{ordered expressions} that construct terms from specified positions in a data-defined sequence. A \emph{point expression} supplies a tuple expression at one position, while a \emph{range reduction} supplies expressions at several positions to a reducer. The \over clause specifies the ordering, and \within identifies independent sequences, such as the readings for each pressure gauge. The core syntax is:
    
    \begin{grammar}
    ordered-expression ::=
        (point-expression | range-reduction)
        "over" "(" ordering-key ["asc" | "desc"] ["cyclic"]
                   ["within" partition-key] ")"
    \end{grammar}
    Ordering and partition keys accept similar forms to reduction keys, but
    parentheses around a nonempty column list are optional.
    
    By default, each sequence has a first and last position, and selections beyond those boundaries encounter missing positions. The optional \dqlkw{cyclic} keyword instead makes the ordering wrap around within each sequence: the first position's predecessor is the last, and the last position's successor is the first. This is useful for constraints over repeating schedules, such as linking Sunday to Monday in a weekly cycle.
    
    \paragraph{Point Expression} In Figure~\ref{fig:meter-repair}, the pressure-gauge repair query uses the following constraint rule to ensure that consecutive corrected readings from the same pressure gauge differ in magnitude by at most \texttt{maxStep} (two bar for \texttt{G1} and three bar for \texttt{G2}):
    \begin{deciqlcode}
    abs(corrected - |\at|(|\dqlkw{previous}|: corrected) 
        |\over| (timestamp |\within| gaugeID)) <= maxStep
    \end{deciqlcode}
    For each row, \texttt{\over (timestamp \within{} gaugeID)} identifies an \emph{ordered sequence} for that row's pressure gauge, with positions in the sequence determined by \texttt{timestamp}. 
    
    The rule uses a \emph{point selector}, \dqlkw{at}, to refer to the previous corrected reading in the same pressure gauge's sequence. Point expressions have the following syntax:
    \begin{grammar}
    point-expression ::=
        "at" "(" position ["else" tuple-expression]
             ":" tuple-expression ")"
    
    position ::= "first" | "last"
               | [offset] ("previous" | "next")
    
    offset ::= data-expression
    \end{grammar}
    The offset must be a \emph{data expression}, which uses only constants
    and stored column values, with no decision references; it defaults to 1.
    An \texttt{else} fallback may be a tuple expression containing decision
    references, evaluated at the current row when the selected position is missing.
    
    In the above constraint rule, subtracting the selected reading from the current \texttt{corrected} value and taking the absolute value bounds the difference between consecutive readings. Using the pressure limits in Figure~\ref{fig:meter-repair}, the rule generates the following constraints, with subscripts identifying the pressure gauge and timestamp:
    \[
    \begin{aligned}
    |\mathit{corrected}_{G1,2}-\mathit{corrected}_{G1,1}| &\leq 2,\\
    |\mathit{corrected}_{G1,3}-\mathit{corrected}_{G1,2}| &\leq 2,\\
    |\mathit{corrected}_{G1,4}-\mathit{corrected}_{G1,3}| &\leq 2,\\
    |\mathit{corrected}_{G2,2}-\mathit{corrected}_{G2,1}| &\leq 3.
    \end{aligned}
    \]
    Neither pressure gauge's first reading has a predecessor. Without an
    \texttt{else} fallback, \dqlkw{at} returns \texttt{NULL} at that position. This \texttt{NULL} propagates
    through the subtraction and comparison, so the corresponding constraint
    instance is skipped under the general \texttt{NULL} rule introduced at the
    start of Section~\ref{sec:CObodies}.
    
    \paragraph{Range Reduction} The data engineer could also impose a local smoothness constraint rule: each corrected reading must stay within \texttt{maxStep} of the average corrected reading in its neighborhood:
    \begin{deciqlcode}
    abs(corrected -
        avg(|\dqlkw{from previous to next}|: corrected)
            |\over| (timestamp |\within| gaugeID)) <= maxStep
    \end{deciqlcode}
    The rule uses a \emph{range selector}, \dqlkw{from ... to ...}, to select the previous, current, and next positions within the same pressure gauge's sequence and supply their corrected readings to the \texttt{avg} reducer. 
    
    Range reductions have the following syntax:
    \begin{grammar}
    range-reduction ::=
        ("sum" | "avg" | "min" | "max" | "count") "("
            "from" position "to" position
            ["every" stride]
            ["else" tuple-expression | "all"]
            ":" tuple-expression ")"
            
    stride ::= data-expression
    \end{grammar}
    Positions to start and end a range are specified as for point selectors.
    The optional \texttt{every} specifies the spacing between selected positions;
    its default is one, and the stride must be a data expression.
    This is useful for constraints over regularly spaced observations, such as
    bounding total shipments on alternate days in a daily delivery schedule
    with \texttt{\dqlkw{every} 2}.
    
    As we noted earlier with point selectors, a missing position at a sequence boundary contributes \texttt{NULL}. In the previous-reading constraint, that \texttt{NULL} propagates through the subtraction and comparison, causing the constraint instance to be skipped. Here, however, \texttt{avg} ignores \texttt{NULL} and constructs an average from the available readings, as is typical of SQL aggregation semantics. The missing position therefore does not cause the constraint instance to be skipped. This rule generates the following instances, in row order (we replace $corrected$ with $cor$ for brevity):
    \[
    \begin{aligned}
    \texttt{G1},1:\quad&
    \left|\mathit{cor}_{G1,1}
    -\operatorname{avg}(\texttt{NULL},
    \mathit{cor}_{G1,1},
    \mathit{cor}_{G1,2})\right|\leq 2,\\
    \texttt{G1},2:\quad&
    \left|\mathit{cor}_{G1,2}
    -\operatorname{avg}(\mathit{cor}_{G1,1},
    \mathit{cor}_{G1,2},
    \mathit{cor}_{G1,3})\right|\leq 2,\\
    \texttt{G1},3:\quad&
    \left|\mathit{cor}_{G1,3}
    -\operatorname{avg}(\mathit{cor}_{G1,2},
    \mathit{cor}_{G1,3},
    \mathit{cor}_{G1,4})\right|\leq 2,\\
    \texttt{G1},4:\quad&
    \left|\mathit{cor}_{G1,4}
    -\operatorname{avg}(\mathit{cor}_{G1,3},
    \mathit{cor}_{G1,4},
    \texttt{NULL})\right|\leq 2,\\
    \texttt{G2},1:\quad&
    \left|\mathit{cor}_{G2,1}
    -\operatorname{avg}(\texttt{NULL},
    \mathit{cor}_{G2,1},
    \mathit{cor}_{G2,2})\right|\leq 3,\\
    \texttt{G2},2:\quad&
    \left|\mathit{cor}_{G2,2}
    -\operatorname{avg}(\mathit{cor}_{G2,1},
    \mathit{cor}_{G2,2},
    \texttt{NULL})\right|\leq 3.
    \end{aligned}
    \]
    
    If the constraint should apply \textit{only} where \texttt{all} three positions exist, we can instead write:
    \begin{deciqlcode}
    abs(corrected -
        avg(|\dqlkw{from previous to next all}|: corrected)
            |\over| (timestamp |\within| gaugeID)) <= maxStep
    \end{deciqlcode}
    With \dqlkw{all}, only the instances for \texttt{G1}'s readings at timestamps 2 and 3 remain; neither row for \texttt{G2} has a complete three-position neighborhood. 
    
    \paragraph{Why do we not reuse SQL's windowing syntax?}
    
    SQL's windowing syntax can express positional relationships, but it becomes cumbersome when an ordered expression needs explicit boundary behavior, cyclic ordering, or strides between selected positions. For example, requiring a reading to stay within \texttt{maxStep} of its three-position neighborhood average, only where the complete neighborhood exists, would require a specification that resembles the following if we reuse SQL's syntax:
    \begin{deciqlcode}
    abs(corrected -
        |\sqlkw{case when}| count(*) |\sqlkw{over}| (
            |\sqlkw{partition by}| gaugeID |\sqlkw{order by}| timestamp
            |\sqlkw{rows between}| 1 |\sqlkw{preceding and}| 1 |\sqlkw{following}|
        ) = 3 |\sqlkw{then}|
            avg(corrected) |\sqlkw{over}| (
                |\sqlkw{partition by}| gaugeID |\sqlkw{order by}| timestamp
                |\sqlkw{rows between}| 1 |\sqlkw{preceding and}| 1 |\sqlkw{following}|
            )
        |\sqlkw{else}| NULL |\sqlkw{end}|) <= maxStep
    \end{deciqlcode}
    The count checks that all three positions exist before constructing the average. On the other hand, with our syntax, the goal is to keep ordered expressions readable. We use simple positional notation---\dqlkw{first}, \dqlkw{last}, \dqlkw{previous}, and \dqlkw{next}, with optional offsets for the latter two---to specify the neighborhood, and \dqlkw{all} to require that it be complete.

    \begin{figure*}[!t]
\centering
\begin{minipage}[t]{0.485\textwidth}
\centering
\textbf{\deql (94 words)}\par
\begin{deciqlcode}[equal height group=relief-comparison,arxiv code options={fontsize=\scriptsize,breaklines=true,commandchars=\\\{\}}]
|\dqlkw{create candidates}| depot_options |\dqlkw{decision key}| (depotID) |\sqlkw{as}|
|\sqlkw{select}| depotID, stock, opening_cost |\sqlkw{from}| Depots;
|\dqlkw{create candidates}| route_options |\dqlkw{decision key}| (routeID) |\sqlkw{as}|
|\sqlkw{select}| routeID, depotID, regionID, capacity,
       unit_cost, demand, priority
|\sqlkw{from}| Routes |\sqlkw{join}| Regions |\sqlkw{using}| (regionID);
|\dqlkw{decide}| relief_plan |\sqlkw{from}| depot_options d |\sqlkw{join}| route_options r
  |\sqlkw{on}| d.depotID = r.depotID
|\dqlkw{decision columns}| (open |\sqlkw{binary}| |\sqlkw{on}| d,
  ship |\sqlkw{integer}| |\sqlkw{between}| 0 |\sqlkw{and}| capacity |\sqlkw{on}| r)
|\dqlkw{subject to}|
  ship <= capacity * open,
  sum(ship) <= stock |\dqlkw{by}| d.depotID,
  sum(ship) |\sqlkw{filter}| (|\sqlkw{where}| priority = 'critical')
    >= demand |\dqlkw{by}| regionID
|\dqlkw{minimize}| sum(unit_cost * ship) + sum(opening_cost * open);
|\sqlkw{select}| * |\sqlkw{from}| relief_plan;
\end{deciqlcode}
\end{minipage}\hfill
\begin{minipage}[t]{0.485\textwidth}
\centering
\textbf{\SolveDB (90 words)}\par
\begin{deciqlcode}[equal height group=relief-comparison,arxiv code options={fontsize=\scriptsize,breaklines=true,commandchars=\\\{\}}]
|\dqlkw{solveselect}| r(ship) |\sqlkw{as}| (
  |\sqlkw{select}| *, |\sqlkw{null}|::|\sqlkw{int}| |\sqlkw{as}| ship |\sqlkw{from}| Routes)
|\sqlkw{with}| d(open) |\sqlkw{as}| (
  |\sqlkw{select}| *, |\sqlkw{null}|::|\sqlkw{int}| |\sqlkw{as}| open |\sqlkw{from}| Depots)
|\dqlkw{minimize}| (|\sqlkw{select}| (|\sqlkw{select}| sum(unit_cost * ship) |\sqlkw{from}| r)
       + (|\sqlkw{select}| sum(opening_cost * open) |\sqlkw{from}| d))
|\dqlkw{subjectto}|
  (|\sqlkw{select}| 0 <= open <= 1 |\sqlkw{from}| d),
  (|\sqlkw{select}| 0 <= ship <= capacity * open
   |\sqlkw{from}| r |\sqlkw{join}| d |\sqlkw{using}| (depotID)),
  (|\sqlkw{select}| sum(ship) <= stock
   |\sqlkw{from}| r |\sqlkw{join}| d |\sqlkw{using}| (depotID)
   |\sqlkw{group by}| depotID, stock),
  (|\sqlkw{select}| sum(ship) >= demand
   |\sqlkw{from}| r |\sqlkw{join}| Regions |\sqlkw{using}| (regionID)
   |\sqlkw{where}| priority = 'critical'
   |\sqlkw{group by}| regionID, demand)
|\sqlkw{using}| solverlp.cbc();
\end{deciqlcode}
\end{minipage}
\caption{The disaster-relief query of Figure 1 in \deql\cite{deql} and SolveDB\cite{solveDB,solveDBplus}, compared with 64 words in our language (ratios 0.68 and
0.71, respectively). The \deql formulation declares depot and route candidates separately, then solves a named decision problem
and retrieves its result with a separate SELECT. The SolveDB formulation uses nested queries for the objective and constraints,
repeats joins across constraints, and explicitly selects a solver. In contrast, our language integrates decision declarations and output
projection into one SELECT query.}
\label{fig:relief-language-comparison}
\Description{Equivalent relief queries expressed in DeQL and SolveDB.}
\end{figure*}

    \subsection{Language Comparisons}
    \label{sec:experiment}

\deql~\cite{deql} is the closest language to ours\footnote{Close in name, too: we typeset \deql in a different font to keep it
distinct from \deciql.}. Both give decisions,
constraints, and objectives dedicated syntax and generate a family of
constraint instances from the data, rather than writing each constraint as a
nested SQL subquery, as \SolveDB~\cite{solveDB} does. We first describe three
features of our language that let users state constraints and objectives more
directly than with \deql. We then evaluate language conciseness against both \deql and
\SolveDB.
\begin{itemize}[wide]
    \item \textit{Independent constraint and reduction keys.} \deql derives each aggregate's group from the constraint it appears in, so a
constraint and its aggregates always share one grouping. It therefore cannot
directly express a constraint such as ``no route ships more than 110\% of the
average shipment of the routes serving its region'', which applies per route
but averages per region. In our language, \per sets the level at which the
constraint applies and \by sets each aggregate's group, independently.
\item \textit{Nested reductions.} \deql does not support the direct expression of nested reductions. In contrast, we can, for example, directly minimize
the largest amount by which a route's shipment exceeds its regional average with nested reductions
(Section~\ref{sec:nested-anr}); \deql would need an auxiliary bound variable
and a constraint for each route.

\item \textit{Richer ordered expressions.}
\deql expresses ordered constraints with SQL window functions such as
\texttt{LAG} and \texttt{FIRST\_VALUE}. Our ordered expressions add control
over how a sequence is traversed: wrapping around at the end of a sequence
(\texttt{\dqlkw{cyclic}}), skipping positions (\texttt{\dqlkw{every}}), and
deciding what happens at sequence boundaries, either supplying a fallback
value (\texttt{\dqlkw{else}}) or requiring a complete range
(\texttt{\dqlkw{all}}).
\end{itemize}

\paragraph{Language conciseness.}
We rewrote every comparable example query from the \deql and \SolveDB papers
and repositories in our language, keeping the original identifiers and
labels, and counted the words in each version.
Table~\ref{tab:syntactic-conciseness} reports the ratio of our word count to
the original's; a ratio below one means our query is shorter. Our queries were
shorter in all 22 examples, by 17\% on average compared with \deql and by
27\% compared with \SolveDB. Our language, \deql, and \SolveDB formulations of all queries, along with the scripts used to compute the conciseness metrics, are publicly available\footnote{\url{https://github.com/huda-lab/decidb/tree/master/conciseness}}. Figure~\ref{fig:relief-language-comparison} illustrates the syntactic differences with \deql and \SolveDB formulations of the disaster-relief query in Figure~\ref{ex:relief}.

    \begin{table}[ht]
    \centering
    \small
    \begin{tabular}{@{}lrrc@{}}
    \toprule
    Comparison & Examples & Mean ratio & 95\% CI\\
    \midrule
    \deciql / \deql & 13 & 0.828 & $[0.76, 0.90]$\\
    \deciql / \SolveDB & 9 & 0.732 & $[0.63, 0.84]$\\
    \bottomrule
    \end{tabular}
    \caption{Query-length ratios measured in words.}
    \label{tab:syntactic-conciseness}
    \end{table}

    \subsection{Language Limitations and Extensions}
    \label{sec:future}

\deciql expresses decisions as one scalar value per key, over data-defined
groups and sequences, with constraint rules combined by conjunction. Three
kinds of requirements that arise in decision problems fall outside this design or fit it only awkwardly. Each is best served by solver families beyond the MILP solvers that \decidb
currently integrates with, so native support needs both new language
constructs and new solver adapters.

\begin{itemize}[wide]
\item \textit{Structured decisions.} Some decisions are not values but structures, such as an order, a set, or a matrix. \deciql can constrain consecutive readings because their order is stored in the database, but it cannot make the order itself the decision, such as choosing the sequence in which a truck visits the relief regions. This can be emulated with an auxiliary Boolean decision for every pair of regions, indicating whether the truck drives directly from one to the other, but far less directly than declaring the visiting order as the decision. Similarly, repairing a table of pairwise correlations means deciding the whole table at once: if two variables are both strongly correlated with a third, they cannot be uncorrelated with each other, so the decision is a matrix. Native support needs new decision types, together with constraint-programming solvers for orders and schedules, and semidefinite programming solvers for matrices.

\item \textit{Logical combinations.} \deciql cannot require that at least one of two constraint rules hold, or that one rule hold only if another does. Supporting such disjunctions and implications requires new syntax for combining rules, and either a SAT solver or indicator constraints introduced automatically when constructing the MP for a MILP solver.

\item \textit{Combinatorial constraints.} Constraint-programming
languages offer combinatorial constraint primitives that state a
requirement over a whole collection of decisions. \texttt{allSame} requires them to take the same value, and \texttt{allDifferent} requires pairwise distinct values
\deciql expresses some of these but only indirectly. For example, requiring all routes into R2 to ship the same amount can be written as
\texttt{\when regionID =  'R2': ship = avg(ship) \by (regionID)}, which is equivalent but does not directly state that the shipments must be equal. Native
support could add these primitives as new reducers that reuse \deciql's group, predicate, and range selection but produce a series of conditions, such as $x_1 = x_2 = ... = x_n$, or $x_i \neq x_j$ for every pair of decisions within a collection; \decidb would compile these reductions into MILP encodings or pass them directly to a constraint-programming solver if available.
\end{itemize}

\begin{figure}[!b]
\centering
\begin{tikzpicture}[
  font=\footnotesize,
  stage/.style={draw, rounded corners, fill=blue!8, thick,
    minimum height=0.5cm, minimum width=2.0cm, align=center, inner sep=2pt},
  augment/.style={draw, rounded corners, fill=orange!12, dashed,
    minimum height=0.5cm, minimum width=5cm, align=center, inner sep=2pt,
    font=\footnotesize},
  substep/.style={draw, rounded corners, fill=orange!20,
    minimum height=0.6cm, minimum width=1.5cm, align=center, inner sep=1pt,
    font=\footnotesize},
  arr/.style={-{Stealth[length=1.4mm]}, thick},
  darr/.style={-{Stealth[length=1.3mm]}, dashed},
]
\node[stage] (parse) at (-0.75, 0)    {Parser};
\node[stage] (bind)  at (-0.75,-0.75) {Binder};
\node[stage] (plan)  at (-0.75,-1.50) {Planner};
\node[stage] (opt)   at (-0.75,-2.25) {Optimizer};
\node[stage] (phys)  at (-0.75,-3.00) {Executor};
\draw[arr] (parse) -- (bind);
\draw[arr] (bind)  -- (plan);
\draw[arr] (plan)  -- (opt);
\draw[arr] (opt)   -- (phys);

\node[augment] (a-parse) at (3.2, 0)    {Recognizes decision clauses, builds ASTs};
\node[augment] (a-bind)  at (3.2,-0.75) {Resolves names and types,\\normalizes expressions};
\node[augment] (a-plan)  at (3.2,-1.50) {Places the logical \decide operator};
\node[augment] (a-opt)  at (3.2,-2.25) {Rewrites or retains \decide};
\node[augment] (a-phys)  at (3.2,-3.00) {Runs rewritten plan or retained \decide};
\foreach \s/\a in {parse/a-parse,bind/a-bind,plan/a-plan,opt/a-opt,phys/a-phys}
  \draw[darr] (\s) -- (\a);

\node[substep,minimum width=1.35cm,minimum height=.95cm] (sink)
  at (-1.1,-4.525) {};
\node[substep,minimum width=3.9cm,minimum height=.95cm] (finalize)
  at (1.775,-4.525) {};
\node[substep,minimum width=1.85cm,minimum height=.95cm] (source)
  at (4.9,-4.525) {};
\node[anchor=north,font=\scriptsize\bfseries,inner sep=3pt]
  at (sink.north) {Sink};
\node[anchor=north,font=\scriptsize\bfseries,inner sep=3pt]
  at (finalize.north) {Finalize};
\node[anchor=north,font=\scriptsize\bfseries,inner sep=3pt]
  at (source.north) {Source};
\node[font=\scriptsize,align=center] at (-1.1,-4.65)
  {Buffer input\\chunks};
\node[font=\scriptsize,align=center] at (4.9,-4.65)
  {Append decisions,\\emit tuples};
\node[substep,fill=blue!8,minimum width=1cm,minimum height=.4cm,
  font=\scriptsize] (extract) at (.5,-4.65) {Extract};
\node[substep,fill=blue!8,minimum width=1.35cm,minimum height=.4cm,
  font=\scriptsize] (instantiate) at (1.85,-4.65) {Instantiate};
\node[substep,fill=blue!8,minimum width=.85cm,minimum height=.4cm,
  font=\scriptsize] (solve) at (3.125,-4.65) {Solve};
\draw[arr] (extract) -- (instantiate);
\draw[arr] (instantiate) -- (solve);
\draw[arr] (sink) -- (finalize);
\draw[arr] (finalize) -- (source);
\draw[dashed] (a-phys.south) -- ++(0,-0.45)
  node[right,font=\scriptsize] {if retained} -| (sink.north);

\begin{scope}[on background layer]
  \node[draw, dotted, fit=(sink)(finalize)(source), inner sep=3pt,
        label={[font=\small]below: The {physical \decide} operator}] {};
\end{scope}
\end{tikzpicture}
\vspace{-10pt}
\caption{Decision-query processing through DuckDB's query-processing pipeline.
When retained, the physical \decide operator executes Sink, Finalize, and
Source. A relational
rewrite bypasses these phases.}
\vspace{-15pt}
\label{fig:pipeline}
\Description{Decision-query relational processing pipeline.}
\end{figure}

\begin{figure*}[!t]
\centering
\begin{tikzpicture}[x=1cm,y=1cm,
 rule/.style={font=\footnotesize\ttfamily,align=left,anchor=south},
 red/.style={draw=black,rounded corners=2pt,fill=white,
   align=center,font=\scriptsize\ttfamily,inner sep=2pt},
 root/.style={red,anchor=north},
 op/.style={draw=black,circle,inner sep=1pt,font=\scriptsize\ttfamily},
 box/.style={draw=black,rounded corners=1pt,font=\scriptsize\ttfamily,inner sep=2pt},
 leaf/.style={font=\scriptsize\ttfamily,inner sep=1pt},
 every path/.style={line width=.3pt}]
\node[rule] at (1.8,0)
 {ship \textcolor{blue}{\textbf{between}} 0\\\textcolor{blue}{\textbf{and}} capacity * open};
\node[root] (a) at (1.8,-.25)
 {$N_{1}:\;\mathtt{AND}$ by ()};
\node[box] (ab) at (1.8,-1.6) {BETWEEN};
\node[leaf] (as) at (.8,-2.3) {ship};
\node[leaf] (az) at (1.6,-2.3) {0};
\node[op]   (ax) at (2.6,-2.3) {$\times$};
\node[leaf] (ac) at (2.05,-3.05) {capacity};
\node[leaf] (ao) at (3.15,-3.05) {open};
\draw (a)--(ab) (ab)--(as) (ab)--(az) (ab)--(ax) (ax)--(ac) (ax)--(ao);
\node[rule] at (5.9,0)
 {\textcolor{orange}{\textbf{per}} depotID: sum(ship)\\\textcolor{orange}{\textbf{by}} (depotID) <= stock};
\node[root] (b) at (5.9,-.25)
 {$N_{2}:\;\mathtt{AND}$ by ()\\per depotID};
\node[op]   (bc) at (5.9,-1.6) {$\leq$};
\node[red]  (bs) at (5.3,-2.45)
 {$N_{2A}:\;\mathtt{SUM}$\\by (depotID)};
\node[leaf] (bt) at (6.85,-2.3) {stock};
\node[leaf] (bl) at (5.3,-3.35) {ship};
\draw (b)--(bc) (bc)--(bs) (bc)--(bt) (bs)--(bl);
\node[rule] at (9.85,0)
 {\textcolor{orange}{\textbf{when}} priority = `critical'\\\textcolor{orange}{\textbf{per}} regionID: sum(ship)\\\textcolor{orange}{\textbf{by}} (regionID) >= demand};
\node[root] (c) at (9.85,-.25)
 {$N_{3}:\;\mathtt{AND}$ by ()\\when priority = 'critical'\\per regionID};
\node[op]   (cc) at (9.85,-1.6) {$\geq$};
\node[red]  (cs) at (9.25,-2.45)
 {$N_{3A}:\;\mathtt{SUM}$\\by (regionID)};
\node[leaf] (ct) at (10.95,-2.3) {demand};
\node[leaf] (cl) at (9.25,-3.35) {ship};
\draw (c)--(cc) (cc)--(cs) (cc)--(ct) (cs)--(cl);
\node[rule] at (14.55,0)
 {sum(unit\_cost * ship)\\+ sum(\textcolor{orange}{\textbf{per}} depotID:\\\ \ \ \ \ \ opening\_cost * open)};
\node[root] (d) at (14.55,-.25)
 {$N_{4}:\;\mathtt{UNIQUE}$ by ()};
\node[op]   (dp) at (14.55,-1.6) {$+$};
\node[red]  (dl) at (13.15,-2.3)
 {$N_{4A}:\;\mathtt{SUM}$ by ()};
\node[red]  (dr) at (15.95,-2.3)
 {$N_{4B}:\;\mathtt{SUM}$ by ()\\per depotID};
\node[op]   (dx) at (13.15,-3.05) {$\times$};
\node[op]   (dy) at (15.95,-3.05) {$\times$};
\node[leaf] (du) at (12.55,-3.7) {unit\_cost};
\node[leaf] (ds) at (13.75,-3.7) {ship};
\node[leaf] (dc) at (15.2,-3.7) {opening\_cost};
\node[leaf] (do) at (16.75,-3.7) {open};
\draw (d)--(dp) (dp)--(dl) (dp)--(dr) (dl)--(dx) (dr)--(dy)
 (dx)--(du) (dx)--(ds) (dy)--(dc) (dy)--(do);
\end{tikzpicture}
\caption{ASTs for the three constraint rules and objective of
the disaster-relief query in Figure~\ref{ex:relief}. \texttt{AND} requires
every generated constraint instance to hold; \texttt{UNIQUE} checks that
 there is exactly one objective instance.}
\label{fig:expression-trees}
\Description{Relief query constraint and objective abstract syntax trees.}
\end{figure*}

\section{The \decidb architecture}
\label{Architecture}

This section describes the principal design choices and components of
\decidb, which extends \duckdb to compute decisions as part of SQL query
execution. In general, processing a decision query involves two steps:
constructing a mathematical program (MP) from the query and its input data
within \decidb, and solving that MP within a solver. Integrating these steps
into query processing allows joint optimization of the relational computations
and the constructed MP. For certain problem classes, this integration also
enables \emph{relational rewrites}: \decidb can compute an optimal assignment
using relational operations alone, avoiding MP construction and solving
altogether. We describe each stage of the query-processing pipeline, including relational rewrites within the optimizer
(Section~\ref{sec:optimizer}) and MP construction and solver invocation within
the executor (Section~\ref{sec:construction}).

Before describing how \decidb processes a query, we explain why we implement it on \duckdb rather than on a server-oriented row store such as \postgres. There are three reasons:
\begin{enumerate}[wide]
\item \textit{Efficiency. }Constructing an MP is itself an analytical workload: it scans, joins, and aggregates many tuples to produce arrays of variable bounds, constraint coefficients, and objective coefficients.
\duckdb supplies the columns referenced by the \decide clause
as batches of column vectors. The physical \decide operator uses these vectors to efficiently
evaluate data-only expressions and compute the required coefficients.

\item \textit{Ease of Deployment. }\decidb changes the parser, binder, planner, optimizer, and executor rather than adding only a client-side modeling layer. 
Our modified \duckdb runs directly within the application and reads and writes
the single database file, so users need not install or administer a separate database
server.

\item \textit{Data Interoperability.} \duckdb can query data where analytical applications already keep it,
including columnar files, Arrow objects, and in-memory data frames. A decision
query can operate directly on these representations without first loading them
into a separate server or exporting them to a modeling application.

\end{enumerate}

\paragraph{Query-Processing Pipeline}

A query plan describes how operators such as scans, joins, and filters turn
input tables into a result. For a decision query, the planner adds a logical
\decide operator (Figure~\ref{fig:pipeline}), whose output includes the input
columns together with the declared decision columns. The values of these
decision columns are computed during execution.
Before optimization, this operator stores a \textit{logical} MP: the
\textit{bound} decision declarations, constraints, and objective, with each name resolved
to the input column or decision it refers to. If the logical MP matches a
rewrite rule, the optimizer replaces the logical \decide with a relational plan that
computes the decisions directly. Otherwise, the
executor uses the input rows to build the \textit{physical} MP, including
its variables, coefficients, and constraint bounds, and passes it to the solver.
In both cases, subsequent SQL operators can use the computed decisions like
any other columns.

We extend each stage of \duckdb query-processing pipeline just enough to
carry a decision query into a logical \decide operator
(Figure~\ref{fig:pipeline}), which holds the logical MP.

\subsection{Parser}
\label{sec:parser}
\label{sec:expression-trees}
The parser recognizes decision declarations, constraints, objectives, and the
optional \diagnose prefix, which requests explanations and suggested repairs
for infeasible or unbounded queries (Section~\ref{sec:diagnostics}). It checks syntax,
clause placement, and decision types, and constructs an abstract syntax tree
(AST) for each constraint rule and the objective
(Figure~\ref{fig:expression-trees}). Leaves represent constants, stored columns,
and decisions; internal nodes represent operators such as arithmetic,
comparisons, and reductions.

As shown in Figure~\ref{fig:expression-trees}, each constraint AST has an
\texttt{AND} root that requires all generated
constraint instances to hold. The objective AST has a \texttt{UNIQUE} root
that requires exactly one objective instance and reports an error otherwise.\footnote{\texttt{AND} reduces constraint instances by conjunction. \texttt{UNIQUE} reduces the objective's expression instances to a single expression, reporting an error unless exactly one instance exists. Both are internal AST nodes, not additional query syntax.}

\subsection{Binder}
The binder resolves stored and decision columns against the relations and
aliases in \texttt{FROM}. For each decision declaration, it records the
column's name, declared type, and decision key and adds the column to the
logical \decide operator's output schema without modifying the base relation.
The binder also binds the keys of \per, \by, \over, \within, and the \when
conditions, checking that they reference only stored data, not decision
columns. It recursively binds reducer bodies, including nested reductions.

The binder also normalizes arithmetic subtrees in the ASTs by expanding expressions and
collecting like terms. The resulting ASTs record whether expressions are
linear, quadratic, or otherwise nonlinear in the decision variables. Later stages use this classification to determine applicable solver backends and solution strategies.

\subsection{Planner}
The planner inserts a logical \decide operator after the scans, joins, and
filters that produce its input relation, but before subsequent SQL projection
and grouping. The operator carries the bound decision declarations,
constraints, and objective, and its output schema includes the decision
columns.
For a query prefixed with \diagnose, the planner adds a diagnostic operator
that returns a diagnosis relation instead of the ordinary decision-query
result (Section~\ref{sec:diagnostics}).

\subsection{Optimizer}
\label{sec:optimizer}
The optimizer decides where to \textit{place} the physical \decide operator and whether to
\textit{implement} it using a relational plan or retain it to construct and solve an MP.

\subsubsection{Placement}
\label{sec:optimizer-placement}
The optimizer may move \decide below a join if its decision declarations,
constraints, and objective reference only one join input, and the join
neither filters nor duplicates that input's tuples. In this case, the logical MP
can be constructed from that input alone, and the join subsequently attaches
the other input's columns to the computed decisions.

\subsubsection{Implementation}
\label{sec:optimizer-implementation}
The optimizer chooses the physical implementation of the \decide operator.
If a relational rewrite applies, the optimizer replaces \decide with an
equivalent relational plan, avoiding MP construction and solving
(Section~\ref{sec:query-rewrites}). Otherwise,
it estimates the size of the MP---the number of its decision variables and constraints---to determine whether to choose a physical \decide that constructs the full physical MP and passes it directly to the solver, or to instead apply an approximation algorithm such as Progressive Shading~\cite{progressiveShading} or SketchRefine~\cite{PaQL}. These algorithms solve several smaller, tractable mathematical subproblems to produce approximate decisions.\footnote{The current prototype constructs and solves the full MP when no relational rewrite applies; approximation-based implementations are not yet supported.
}
Because these strategies operate over precomputed data partitions, choosing one of them also inserts the required partitioning into the relational plan if the data is not pre-partitioned.
\texttt{EXPLAIN} exposes the resulting plan: a relational plan when a relational rewrite applies, or a plan containing the physical \decide operator otherwise.

\begin{figure*}[!t]
\centering
\includegraphics[width=1\textwidth]{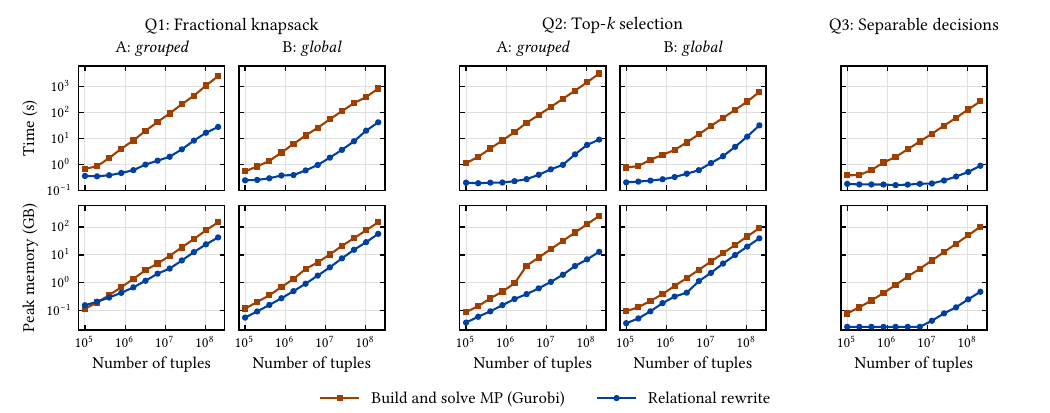}
\caption{End-to-end time (top) and peak memory (bottom) of relational rewrites vs. building and solving an MP, both using 32 threads, on TPC-H (medians of three runs; full queries are in the Appendix~\ref{app:queries}).}
\label{fig:experiment}
\Description{Relational rewrite benchmark comparing execution time across supported query formulations.}
\end{figure*}

\subsubsection{Relational Rewrites}
\label{sec:query-rewrites}
Some optimization problems admit optimal solutions through relational
operations alone. A rewrite replaces the logical \decide operator with such a
computation, avoiding MP construction and solving. Each rewrite pairs
conditions that establish when it is valid with a \emph{rewrite plan} that
computes the decision columns with a relational query. \emph{Structural conditions} restrict the
decision domains, constraint forms, and objective form, and are checked
against the logical MP. \emph{Data conditions} restrict bounds and
coefficients, for example requiring them to be nonnegative, and are checked
using database metadata. If either kind of condition cannot be satisfied,
the query keeps the physical \decide operator. \decidb currently supports rewrites within three problem classes:
\begin{enumerate}[wide]
\item \textbf{\textit{Fractional knapsack.}} In this class, decisions compete
for a shared budget, and each can take any value between its bounds. A
typical example is packing divisible goods into a knapsack of limited capacity
to carry the most value.
\textit{Structural conditions:} decisions are continuous with lower and upper
bounds; the objective maximizes a linear benefit; and a single constraint
limits the weighted sum of the decisions, either within each group or over
the whole input.
\textit{Data conditions:} weights and benefits are positive.
\textit{Rewrite plan:} each decision first receives its lower bound, and the
rest of the budget is distributed greedily: tuples with the highest benefit
per unit of weight are served first. The plan sorts each group by this ratio
and uses a cumulative sum to track the remaining budget. Each decision is
raised to its upper bound while the budget allows, the next decision receives
whatever budget remains, and all later decisions stay at their lower bound.

\item \textbf{\textit{Top-$k$ selection.}} In this class, each decision is a
yes-or-no choice, and at most $k$ tuples may be chosen. A typical example is
shortlisting the $k$ best-scoring candidates.
\textit{Structural conditions:} decisions are Boolean; the objective maximizes
a linear score; and a single constraint limits how many decisions are true,
either within each group or over the whole input.
\textit{Data conditions:} none.
\textit{Rewrite plan:} the plan ranks the tuples in each group by score with a
window function. A projection sets a decision to true if its tuple ranks
within the top $k$ and has a positive score, and to false otherwise.

\item \textbf{\textit{Separable decisions.}} In this class, each decision can
be set on its own. A typical example is repairing out-of-range values, where
each value is set to the nearest value within its allowed range.
\textit{Structural conditions:} every constraint references a single decision,
and the objective is separable: it is a sum of terms, each of which depends on
only one decision. Since any linear objective is separable, the deciding
condition is usually the constraints: a single shared constraint, such as a
budget, couples all decisions and places the query outside this class. The
rewrite applies when each single-decision problem has a closed-form solution.
For example, if the objective minimizes the squared distance to a
target $t$ within bounds $[\ell, u]$, a decision takes $t$ if it is in range
and the nearest bound otherwise: $x = \min(u, \max(\ell, t))$. Under a linear
objective, a decision simply takes one of its bounds. \textit{Data conditions:} none.
\textit{Rewrite plan:} a single projection computes the closed-form value for
every decision, without sorting, grouping, or aggregation.

\end{enumerate}

\subsubsection{Query Performance under Relational Rewrites}
\label{sec:rewrite-performance}
We compare relational rewrites against constructing the MP and solving it
with \gb\cite{gurobi}. Both methods use 32 threads on a machine with four Intel Xeon Gold 6230 processors (80 physical cores total) and 403.7 GB of RAM. We measure end-to-end wall time and peak memory
and report medians over three runs. All queries run over the TPC-H
\texttt{partsupp} table, with one decision per tuple. We double the scale
factor from 0.125 to 256, yielding 100K to 204.8M tuples.

We evaluate five queries, listed in the Appendix~\ref{app:queries}. Fractional
knapsack (Q1) and top-$k$ selection (Q2) each come in two variants. The
grouped variants (Q1A, Q2A) impose a separate limit on each group, a budget
for Q1 and a selection limit for Q2. The global variants (Q1B, Q2B) impose
one limit on the whole input (\texttt{\per ()}). The two variants differ in how much the rewrite must sort: grouped rewrites
sort each group independently, whereas global rewrites sort the entire input. 
Sorting many small groups is cheaper and parallelizes more easily than one
large sort. Q3 is a separable
query: it minimizes $\sum_i (x_i - t_i)^2$ subject to $\ell_i \le x_i \le u_i$,
so each decision takes the value closest to its target within its bounds,
computed by a per-row projection. Since every decision is independent, Q3 has
no grouped variant.

Figure~\ref{fig:experiment} shows the results. At 204.8M decisions, the
rewrites are $19$--$342\times$ faster and use $2.3$--$218\times$ less peak
memory. Most of the \gb path's time goes to solving rather than to
constructing the MP. For both Q1 and Q2, the rewrites gain more over \gb on
the grouped variants than on the global ones, whose rewrites must sort the
entire input before assigning decisions. The memory gap is widest for Q3,
whose rewrite is a single streaming projection.

\subsection{Executor}
\label{sec:construction}

\begin{figure}[t]
\centering
\begin{tikzpicture}[x=1cm,y=1cm,
  op/.style={draw=black!60,rounded corners=1.5pt,fill=white,inner sep=2pt,
    align=center,font=\sffamily\scriptsize,minimum width=1.75cm},
  scan/.style={op,minimum width=1.2cm},
  dec/.style={op,draw=black,fill=gray!20,line width=.5pt},
  phase/.style={draw=black!45,rounded corners=1.5pt,fill=white,inner sep=2.5pt,
    align=left,font=\sffamily\scriptsize,text width=4.05cm,anchor=north west},
  flow/.style={->,>=stealth},
  every path/.style={line width=.4pt}]
\node[op,anchor=west] (proj) at (-0.25,0)
  {\textbf{PROJECTION}\\\texttt{routeID,\,\ldots,\,open,\,ship}};
\node[dec]  (dec)  at (0.95,-1.0)  {\textbf{DECIDE}\\\texttt{open, ship}};
\node[op]   (j2)   at (0.95,-2.0)  {\textbf{HASH JOIN}\\\texttt{depotID}};
\node[op]   (j1)   at (0.95,-3.0)  {\textbf{HASH JOIN}\\\texttt{regionID}};
\node[scan] (sd)   at (2.65,-3.0)  {\textbf{SCAN}\\\texttt{Depots}};
\node[scan] (sr)   at (0.3,-4.0)   {\textbf{SCAN}\\\texttt{Routes}};
\node[scan] (sg)   at (1.6,-4.0)   {\textbf{SCAN}\\\texttt{Regions}};
\draw[flow] (sr) -- (j1); \draw[flow] (sg) -- (j1);
\draw[flow] (j1) -- (j2); \draw[flow] (sd) |- (j2);
\draw[flow] (j2) -- (dec);
\draw[flow] (dec.north) -- (dec.north |- proj.south);
\node[phase] (sink) at (3.6,0.3)
  {\textbf{Sink} (parallel)\\buffer incoming column vectors};
\node[phase,below=3pt of sink.south west,anchor=north west] (fin)
  {\textbf{Finalize} (single-threaded)\\[1pt]
   1\,\,Extraction pass: one buffer scan\\
   \hphantom{1\,\,}fills the node and decision maps\\
   2\,\,Instantiation: maps $\to$ sparse MP\\
   3\,\,Solver adapter: reformulate, solve};
\node[phase,below=3pt of fin.south west,anchor=north west] (src)
  {\textbf{Source}\\rescan buffer, append decisions};
\draw[densely dashed,black!45] (dec.north east) -- (sink.north west);
\draw[densely dashed,black!45] (dec.south east) -- (src.south west);
\end{tikzpicture}
\caption{Physical plan of the relief query (Figure~\ref{ex:relief}), abridged from
\texttt{EXPLAIN}, with the three phases of its \decide operator.}
\label{fig:physical-plan}
\Description{Relief query physical plan.}
\end{figure}

A DBMS executor runs a query by executing the operators of its physical plan, each consuming the output of its children. The physical \decide operator takes two inputs: a single input relation, which its child in the plan computes, and the ASTs of the query's constraint rules and objective, which the planner attaches to the operator. For the relief query, \decide is the top-most operator below the final projection,\footnote{In other queries, \decide may sit lower in the plan, for example inside the subplan of a nested decision query.} and its child joins \texttt{Routes}, \texttt{Regions}, and \texttt{Depots} (Figure~\ref{fig:physical-plan}). Since no decision can be computed before all input has arrived, \decide is a blocking operator.

Like other blocking operators in \duckdb, it implements three phases: (i)~\emph{Sink} consumes input chunks in parallel into a columnar buffer. A tuple's position in the buffer serves as its tuple identifier (\texttt{tid}); (ii)~\emph{Finalize} runs once all input has arrived; and (iii)~\emph{Source} emits the buffered tuples with the decision columns appended.

Finalize builds and solves the MP in three steps: 
(i) \emph{extraction} builds a \textit{map} for each AST node with the data the node needs,
(ii) \emph{instantiation} turns the ASTs and their maps into the MP, and 
(iii) \emph{solving} passes the MP to a solver through a \textit{solver adapter}.

\subsubsection{Extraction} 
Constraint and objective instances are generated by three kinds of AST nodes: roots, reducers, and ordered expressions. 
In the rest of this section we call these simply \emph{nodes}. 

For each node $N$, extraction builds a map $M_N$ that holds the data from which the node's instances are built: symbolic expressions for reducers,
constraints or objectives for roots, etc. The map's key $k_N$ groups the input tuples that the node combines. A reducer combines tuples that share a reduction key (\by). A root combines all input tuples, into one conjunction of constraints or into one objective, so it has a single group and an empty map key (\texttt{\by ()}).

Each node also has a \emph{signature} $\pi_N$: the input columns needed to build one instance of its body. These are (i)~the stored columns the body references, (ii)~the keys of the decisions it references, and (iii)~the keys that select each child node's result: for a child nested reducer, its reduction key (\by) and, for a child ordered expression, its partition key (\within) and its ordering key (\over). 
For each group, $M_N$ holds the distinct projections of the group's tuples onto the signature. If $N$ or a node enclosing it has a \when predicate, only tuples that satisfy all of these predicates, $p_N$ are projected. Relationally, $M_N$ is simply:
\begin{center}
\texttt{\sqlkw{select} $k_N$, list(\sqlkw{distinct} $\pi_N$)} \\ \texttt{\sqlkw{from} $R$ 
\sqlkw{where} $p_N$ \sqlkw{group by} $k_N$}
\end{center}

\begin{table}[t]
\centering
\footnotesize
\setlength{\tabcolsep}{2.5pt}
\renewcommand{\arraystretch}{1.12}
\newcolumntype{L}[1]{>{\raggedright\arraybackslash}p{#1}}
\newcommand{\ex}[1]{{\scriptsize\textcolor{black!60}{#1}}}
\newcommand{\exv}[1]{{\scriptsize\texttt{#1}}}
\begin{tabular}{@{}L{2.33cm} L{2.37cm} L{3.4cm}@{}}
\toprule
\textbf{Node} & \textbf{Map key} $k_N$ & \textbf{Signature} $\pi_N$\\
\midrule
Root
  & \texttt{()}
  & Body's references; the constraint key only if the body reads it\\
  \multirow[b]{-7}{=}{\ex{\texttt{\per *: ship \textcolor{blue}{\textbf{between}} 0 \textcolor{blue}{\textbf{and}} capacity * open}}}
  & \exv{()} & \exv{(routeID,capacity,depotID)}\\
\midrule
Reducer
  & Reduction key (\by)
  & Body's references, the expression key (\per), by default \texttt{tid}\\
  \multirow[b]{-7}{=}{\ex{\texttt{sum(ship) \by (depotID)}}}
  & \exv{(depotID)} & \exv{(tid,routeID)}\\
\midrule
Nested reducer
  & Reduction key (\by), extended by enclosing reducer's map key
  & Body's references, the expression key (\per), by default \texttt{tid}\\
  \multirow[b]{-7}{=}{\ex{\texttt{sum(ship) \by (depotID)} \textit{inside} \texttt{max(\ldots) \by (regionID)}}}
  & \exv{(regionID,depotID)} & \exv{(tid,routeID)}\\
\midrule
\begin{minipage}[t]{\linewidth}
\raggedright
Ordered expression\par\smallskip
\ex{\texttt{at(previous: corrected) \over (timestamp \within gaugeID)}}
\end{minipage}
  & \begin{minipage}[t]{\linewidth}
    \raggedright
    \parbox[t][4\baselineskip][t]{\linewidth}{\raggedright
    Partition key (\within), extended by enclosing reducer's map key}\par\smallskip
    \exv{(gaugeID)}
    \end{minipage}
  & \begin{minipage}[t]{\linewidth}
    \raggedright
    \parbox[t][4\baselineskip][t]{\linewidth}{\raggedright
    Body's references, \texttt{tid},\newline
    ordering key (\over), column references in offsets, strides,
    or \texttt{else} fallbacks}\par\smallskip
    \exv{(tid,timestamp)}
    \end{minipage}\\
\bottomrule
\end{tabular}
\caption{Map key and signature of each kind of node, each with an example. A body's references are the stored columns it reads, the keys of the decisions it reads, and the keys that select each child node's result: for a child nested reducer, its reduction key and, for a child ordered expression, its partition and ordering key.}
\label{tab:signatures}
\end{table}

Table~\ref{tab:signatures} lists the map key and the
signature of each kind of node with illustrative examples. For a nested node such as a nested reducer or an ordered expression, its map key also includes the enclosing reducer’s map key so that its groups remain separate within each enclosing scope. During instantiation, these keys connect the node’s results to the parent that uses them.

Since a reducer must combine every contribution, even two identical ones, its signature also includes its expression key. The default expression key is \texttt{\per *}, so when no key is specified, the signature also includes \texttt{tid}. For example, for input tuples $(a, b) = (1, 5), (1,5), (2, 5)$, \texttt{sum(\per a: b)} evaluates to 10, one contribution per distinct $a$, whereas \texttt{sum(b)}, with the default \texttt{\per *}, evaluates to 15, one contribution per tuple. Distinct projections onto $(a, b)$ and onto $(\mathtt{tid}, b)$ yield exactly these contributions. A root, however, combines its instances by conjunction, which is idempotent, so its signature omits its constraint key that its body does not reference. For example, for the same input tuples, the rule \texttt{\per a: x <= b}, with a single decision \texttt{x}, yields the constraint $x \leq 5$ for each distinct $a$. Projecting onto $b$ alone yields one copy instead of two, and the MP is unchanged, since $x \leq 5 \land x \leq 5$ is just $x \leq 5$.

Computing each map separately would scan the buffer once per node. Instead, \decide computes all maps together, as one pipeline of vectorized operators over a single scan of its buffer (Figure~\ref{fig:extraction-ops}). Each map's filter, projection, and grouping become three operators, applied to every vector read from the buffer. A selection $\sigma_{p_N}$ narrows the selection vector of $N$'s parent by $N$'s own \when predicates, and $N$'s children start from the narrowed vector, so a predicate that guards a node and its descendants is evaluated once. A projection $\pi$ evaluates the map key and signature columns with \duckdb's expression executor. A hash insert $H_{k_N}$ then adds the whole vector of keys and projections to the node's hash table, assigning each tuple to its group and dropping duplicate projections; when the signature contains \texttt{tid}, no duplicates exist and the projections are simply appended. Ordered expressions additionally sort each sequence by its ordering key once the scan completes. Figure~\ref{fig:extraction-ops} shows the resulting maps for the
relief query.

\begin{figure*}[ht]
\centering
\newcommand{\T}[1]{\mathrm{T#1}}\newcommand{\D}[1]{\mathrm{D#1}}\newcommand{\R}[1]{\mathrm{R#1}}
\newcommand{\mt}{\ensuremath{\mapsto}}
\begin{tikzpicture}[x=1cm,y=1cm,
  op/.style={draw=black!60,rounded corners=1.5pt,fill=white,inner sep=1.5pt,
    font=\scriptsize,minimum height=.42cm},
  proj/.style={op,minimum width=1.56cm,minimum height=1.0cm,align=center,
    font=\scriptsize\ttfamily},
  hash/.style={op,fill=gray!20,minimum width=1.56cm},
  mname/.style={font=\footnotesize,anchor=south,inner sep=1pt},
  mcont/.style={font=\scriptsize,anchor=south,inner sep=1pt},
  grp/.style={font=\scriptsize\itshape,text=black!55,anchor=south,inner sep=1pt},
  flow/.style={->,>=stealth},
  every path/.style={line width=.4pt}]
\def\dx{1.76}
\def\ys{0}\def\ysig{.75}\def\yp{1.75}\def\yh{2.75}\def\yn{3.2}\def\yc{3.62}
\node[op,fill=gray!20,minimum width=17.3cm,font=\sffamily\scriptsize]
  (scan) at (7.855,\ys) {\textbf{SCAN} of the columnar buffer, one vector at a time};
\node[op] (sig) at (9.83,\ysig) {$\sigma_{\texttt{priority='critical'}}$};
\draw[flow] (scan.north -| sig) -- (sig);
\foreach \p/\h/\n/\c [count=\i from 0, evaluate=\i as \x using {\i<2 ? 2.05*\i : 3.95+1.68*(\i-2)}] in {
  {depotID}/{depotID}/{$\mathit{open}$}/{\begin{tabular}{@{}l@{\hspace{4pt}}l@{}}\textit{key}&\texttt{tid}\\$\D1\mt0$&$1\mt0$\\$\D2\mt1$&$2\mt0$\\&$3\mt1$\end{tabular}},
  {routeID}/{routeID}/{$\mathit{ship}$}/{\begin{tabular}{@{}l@{\hspace{4pt}}l@{}}\textit{key}&\texttt{tid}\\$\T1\mt2$&$1\mt2$\\$\T2\mt3$&$2\mt3$\\$\T3\mt4$&$3\mt4$\end{tabular}},
  {routeID\\capacity\\depotID}/{()}/{$M_{N_1}$}/{\begin{tabular}{@{}l@{}}\texttt{()}\,\mt\\$(\T1,500,\D1)$\\$(\T2,350,\D1)$\\$(\T3,300,\D2)$\end{tabular}},
  {tid\\routeID}/{depotID}/{$M_{N_{2A}}$}/{\begin{tabular}{@{}l@{\,}l@{}}$\D1\mt$&$(1,\T1)$\\&$(2,\T2)$\\$\D2\mt$&$(3,\T3)$\end{tabular}},
  {depotID\\stock}/{()}/{$M_{N_2}$}/{\begin{tabular}{@{}l@{}}\texttt{()}\,\mt\\$(\D1,800)$\\$(\D2,500)$\end{tabular}},
  {regionID\\demand}/{()}/{$M_{N_3}$}/{\begin{tabular}{@{}l@{}}\texttt{()}\,\mt\\$(\R1,450)$\end{tabular}},
  {tid\\routeID}/{regionID}/{$M_{N_{3A}}$}/{\begin{tabular}{@{}l@{\,}l@{}}$\R1\mt$&$(1,\T1)$\end{tabular}},
  {()}/{()}/{$M_{N_4}$}/{\begin{tabular}{@{}l@{}}\texttt{()}\,\mt\,\texttt{()}\end{tabular}},
  {tid\\unit\_cost\\routeID}/{()}/{$M_{N_{4A}}$}/{\begin{tabular}{@{}l@{}}\texttt{()}\,\mt\\$(1,4,\T1)$\\$(2,6,\T2)$\\$(3,3,\T3)$\end{tabular}},
  {depotID\\opening\_cost}/{()}/{$M_{N_{4B}}$}/{\begin{tabular}{@{}l@{}}\texttt{()}\,\mt\\$(\D1,12000)$\\$(\D2,8000)$\end{tabular}}}{
  \node[proj] (p\i) at (\x,\yp) {\p};
  \node[font=\scriptsize,anchor=north west,inner sep=1.5pt] at (p\i.north west) {$\pi$};
  \node[hash] (h\i) at (\x,\yh) {$H_{\texttt{\h}}$};
  \node[mname] (n\i) at (\x,\yn) {\n};
  \node[mcont] at (\x,\yc) {\c};
  \draw[flow] (p\i) -- (h\i);
  \draw[flow] (h\i) -- (n\i);
}
\foreach \i in {0,1,2,3,4,7,8,9}
  \draw[flow] (scan.north -| p\i) -- (p\i);
\draw[flow] (sig.north) -- (p5.south);
\draw[flow] (sig.north) -- (p6.south);
\foreach \xx in {3.0,11.51}
  \draw[densely dotted,black!40] (\xx,.4) -- (\xx,5.15);
\node[grp] at (1.025,4.95) {decisions};
\node[grp] at (7.31,4.95) {constraint rules};
\node[grp] at (14.03,4.95) {objective};
\node[anchor=north,inner sep=0pt,font=\scriptsize] (input) at (7.855,-.45) {%
\setlength{\tabcolsep}{5pt}\renewcommand{\arraystretch}{1.05}%
\begin{tabular}{@{}rlllrrrrrl@{}}
\toprule
\texttt{tid} & \texttt{routeID} & \texttt{depotID} & \texttt{regionID} & \texttt{capacity} & \texttt{unit\_cost} & \texttt{stock} & \texttt{opening\_cost} & \texttt{demand} & \texttt{priority}\\
\midrule
1 & T1 & D1 & R1 & 500 & 4 & 800 & 12000 & 450 & critical\\
2 & T2 & D1 & R2 & 350 & 6 & 800 & 12000 & 600 & standard\\
3 & T3 & D2 & R2 & 300 & 3 & 500 & 8000 & 600 & standard\\
\bottomrule
\end{tabular}};
\draw[flow] (input.north) -- (scan.south);
\end{tikzpicture}
\caption{Extraction for the relief query. At the bottom is the buffered input relation, the join of \texttt{Routes}, \texttt{Regions}, and \texttt{Depots}. Every vector read from the buffer passes through one branch per decision and per AST node (labels as in Figure~\ref{fig:expression-trees}). A selection $\sigma$ narrows the selection vector. A projection $\pi$ evaluates the signature columns, and a hash insert $H_k$ adds them to a hash table on the map key $k$, dropping duplicates. The top row shows the maps after the scan. Each decision has two maps: from its decision key to its variable, and from \texttt{tid} to the tuple's variable. The numbers in the decision maps are the variable indices of Figure~\ref{fig:mp}.}
\label{fig:extraction-ops}
\Description{Relief query extraction branches and keyed maps.}
\end{figure*}

Extraction also builds two maps per decision: one from each decision key to its variable, which instantiation uses to place the right decision variable in each
constraint, and one from each \texttt{tid} to the decision variable of its tuple, which Source uses to attach the solved values to each output tuple as its
decision columns.

\subsubsection{Instantiation.}
\label{sec:expression-evaluation}

Instantiation turns the maps into the MP, one AST at a time. Its output is sparse: each constraint stores its linear terms as a list of variables and coefficients, and any products of decisions as a list of variable pairs and coefficients. This covers the models that \decidb currently supports\footnote{Terms beyond quadratic, such as higher powers or exponentials, would need a representation that keeps them as expression trees, and solvers that accept general nonlinear models; we leave this to future work.}: mixed-integer programs with linear and quadratic terms. 
Functions such as \texttt{abs}, \texttt{min}, and \texttt{max} cannot be written as coefficients times variables. For a constraint such as $3|x| + z \leq 5$ with decision $x$, instantiation introduces an \emph{auxiliary variable} $y$ for the value of $|x|$, rewrites the constraint as $3y + z \leq 5$, and records the link $y = |x|$ separately. Every constraint thus stays linear or quadratic, and each function is isolated in one record, which the solver adapter later passes to solvers that support it natively, such as \gb, or rewrites as linear constraints for those that do not, such as \highs.

Instantiation writes the MP directly as arrays of variable indices, coefficients, and bounds (Figure~\ref{fig:mp}), without first building a symbolic expression for each constraint. Since most constraints reference only a few variables, the arrays stay compact even with millions of constraints. The representation is also independent of any solver.

Instantiation processes each AST from its leaves to its root. Values that depend on a whole group or sequence, such as a sum, the weights of an average, or the value an ordered expression reads at a neighboring position, are computed here, since a group's tuples may arrive in different batches during the scan. For each node, instantiation computes the coefficients and bounds of all map entries at once, as columns, in one vectorized pass. It connects each entry to the results of its child nodes, through their map keys, and to its variables, through the decision maps. At the root, the single map entry keyed by \texttt{()} yields the conjunction of the constraint instances or the single objective expression, which instantiation writes into the MP's sparse representation (Figure~\ref{fig:mp} for the relief query).

Appendix~\ref{app:repair-query} also illustrates the same stages for the
pressure-gauge repair query in Figure~\ref{fig:meter-repair}, showing
how ordered expressions are represented in its ASTs, extraction maps,
and instantiated MP.

\begin{figure}[ht]
\centering
\footnotesize
\setlength{\tabcolsep}{2.6pt}
\renewcommand{\arraystretch}{1.12}
\newcommand{\T}[1]{\mathrm{T#1}}\newcommand{\D}[1]{\mathrm{D#1}}\newcommand{\R}[1]{\mathrm{R#1}}
\begin{tabular*}{\columnwidth}{@{\extracolsep{\fill}}l ccccc@{}}
\midrule
\textbf{Index} & 0 & 1 & 2 & 3 & 4\\
\textbf{Variable} & $\mathit{open}_{\D1}$ & $\mathit{open}_{\D2}$ & $\mathit{ship}_{\T1}$ & $\mathit{ship}_{\T2}$ & $\mathit{ship}_{\T3}$\\
\textbf{Type} & int & int & int & int & int\\
\textbf{Lower} & 0 & 0 & 0 & 0 & 0\\
\textbf{Upper} & 1 & 1 & $\infty$ & $\infty$ & $\infty$\\
\midrule
\end{tabular*}

\medskip
\newcommand{\tagc}[1]{\textcolor{black!55}{\scriptsize #1}}
\newcolumntype{J}{>{\raggedright\arraybackslash}p{1.6cm}}
\newcolumntype{C}{>{\raggedright\arraybackslash}p{1.95cm}}
\newcolumntype{S}{>{\centering\arraybackslash}p{0.85cm}}
\newcolumntype{B}{>{\raggedleft\arraybackslash}p{1.0cm}}
\renewcommand{\arraystretch}{1.18}
\begin{tabular}{@{}r@{\hspace{5pt}}|J C S B|@{}}
\multicolumn{1}{@{}r@{\hspace{5pt}}}{} & \multicolumn{4}{l}{\textbf{Objective} (min)}\\
\cline{2-5}
 & \textbf{Variables} & \multicolumn{3}{l|}{\textbf{Coefficients}}\\
\cline{2-5}
  & $2,\ 3,\ 4,\ 0,\ 1$ & \multicolumn{3}{l|}{$4,\ 6,\ 3,\ 12000,\ 8000$}\\
\cline{2-5}
\multicolumn{5}{c}{}\\[-6pt]
\multicolumn{1}{@{}r@{\hspace{5pt}}}{} & \multicolumn{4}{l}{\textbf{Constraints}}\\
\cline{2-5}
 & \textbf{Variables} & \textbf{Coefficients} & \textbf{Op.} & \textbf{Bound}\\
\cline{2-5}
\tagc{$N_1$\,T1} & $2,\ 0$ & $1,\ -500$ & $\leq$ & $0$\\
\tagc{$N_1$\,T2} & $3,\ 0$ & $1,\ -350$ & $\leq$ & $0$\\
\tagc{$N_1$\,T3} & $4,\ 1$ & $1,\ -300$ & $\leq$ & $0$\\
\tagc{$N_2$\,D1} & $2,\ 3$ & $1,\ 1$ & $\leq$ & $800$\\
\tagc{$N_2$\,D2} & $4$ & $1$ & $\leq$ & $500$\\
\tagc{$N_3$\,R1} & $2$ & $1$ & $\geq$ & $450$\\
\cline{2-5}
\end{tabular}
\caption{The relief query's MP after instantiation: its variables, its objective, and its constraints. The objective and each constraint are stored by their nonzero terms. Each constraint row is one row of the constraint matrix: the indices of its variables, their coefficients, the sense of its inequality, and its bound. The gray tags name the root and instance each row comes from (Figure~\ref{fig:expression-trees}). 
}
\label{fig:mp}
\Description{Instantiated relief mathematical program.}
\end{figure}

\subsubsection{Solving with Solver Adapters.}
A \emph{solver adapter} for each backend, currently \highs~\cite{highs} and
\gb~\cite{gurobi}, translates the instantiated MP into that solver's API calls. This translation is often cheap as most solver APIs take constraints as sparse rows of variable indices and coefficients, which is the form instantiation already produces, so the adapter passes the arrays through without rebuilding expressions. Because all adapters consume the same representation, supporting a new backend requires only a new adapter. Backends differ mainly in the constructs they accept. For example  \gb accepts absolute value as a native constraint, whereas \highs needs auxiliary variables and linear constraints that express the same bound. Each adapter therefore declares what its solver supports. Before translation, \decidb keeps the supported constructs, replaces the others with an equivalent formulation, such as big-$M$ constraints or McCormick envelopes~\cite{mccormick1976} for products of decisions, and rejects the query if no supported formulation exists.

It then calls the solver, which reports an execution outcome: optimal, infeasible, unbounded, or stopped at a limit, and returns the variable assignments. 

Finally, Source emits the output. The solver returns one value per variable index. Source rescans the buffer and, for each tuple, looks up the variable of each decision in the \texttt{tid}-to-variable map built during extraction, and appends that variable's value to the tuple as its decision column.

\subsubsection{Future Implementation Optimizations.}\label{sec:future-implementation} The current \decide operator implementation while straightforward leaves room for improvements. All its steps share one blocking scan, although not all of them need to block: a rule without reducers or ordered expressions builds each constraint from a single tuple and could emit it during the scan, and a node that needs complete groups or sequences could release each one as soon as it is complete if the input arrives grouped or sorted by its map key. Extraction itself works one vector at a time, so it could run in every thread during Sink, overlapping with the join, with per-thread maps merged as \duckdb merges partial aggregates. Instantiation, too, could become an ordinary relational plan: each map is a grouped projection, and each constraint joins a root's projections with the decision maps, so the MP could be produced as a relation of (constraint, variable, coefficient) triples that \duckdb parallelizes and processes out of core. Each AST also reads only some of the joined relations, so its maps could be built from a smaller join, provided the omitted joins neither filter nor duplicate tuples, as with foreign-key joins, and preserve the tuple identities that decisions with the default key rely
on. Finally, many decision queries separate into independent subproblems by inspecting the sparsity of the MP: Detecting such \textit{separable} decision sub-problems would also allow \decide to be pushed below a join.

\newlength{\savedtextfloatsep}
\setlength{\savedtextfloatsep}{\textfloatsep}
\setlength{\textfloatsep}{8pt plus 2pt minus 2pt}
\section{Diagnostics}
\label{sec:diagnostics}

A decision query can execute completely and still return no assignment. This occurs in two cases:\footnote{A timeout is a third, ambiguous outcome: the MP may be slow, infeasible, or unbounded. Diagnosing timeouts is future work.}

\begin{enumerate}
    \item \textit{Infeasibility.} The \suchthat constraints cannot all be satisfied, so no valid assignment exists. \decidb logs and raises an exception.
    \item \textit{Unboundedness.} The objective improves without limit
    while the constraints hold. Again, the solver produces no decision values here. \decidb logs and raises an exception.
\end{enumerate}

To diagnose these two cases, a user simply prefixes their decision query with \diagnose. \decidb then suggests \textit{repairs}: a few edits to the query\footnote{We are also exploring the potential for data repairs: changing the input rows rather than
the query.} that may result in a feasible and optimal answer.\footnote{Our diagnostic method prefers fewer edits but neither guarantees minimality nor fixes that will always result in optimal answers. This is a known hard problem~\cite{amaldi1995complexity}.} \diagnose returns a \emph{diagnosis relation}. Table~\ref{tab:diagnose-columns} defines its schema. Each row is one suggested edit
to the query, and the edit rows together form a single set of edits intended
to be applied jointly. For edits that restore feasibility, a final row also reports the new objective after query repair.
Feasibility and boundedness generally depend on both the query and the data. The disaster-relief query in Figure~\ref{ex:relief} is feasible on the data shown, but if R2 becomes a critical
region and route T2's capacity drops to 250, the routes into R2 carry 50 units
less than R2's demand and the query becomes infeasible as no assignment of values to \texttt{ship} would satisfy \texttt{\when priority = `critical' \per regionID: sum(ship) \by (regionID) >= demand}.

\begin{table*}[th]
\footnotesize
\setlength{\tabcolsep}{6pt}
\begin{tabularx}{\textwidth}{@{}l>{\raggedright\arraybackslash}X>{\raggedright\arraybackslash}X@{}}
\toprule
\textbf{Column} & \textbf{Infeasible query} & \textbf{Unbounded query}\\
\midrule
\texttt{outcome} & \texttt{infeasible} & \texttt{unbounded}\\
\texttt{clause} & the constraint rule to edit, as written, including its
  \per key & the declaration of the unbounded decision, including its
  \per key\\
\texttt{repair} & the rule after the edit & the constraint rule to add\\
\texttt{kind} & \texttt{add offset} if the bound is computed from stored
  data; \texttt{change literal} if the bound is a constant in the query; & \texttt{add bound} indicates that a new constraint rule that upper or lower bounds the decision variable is needed\\
\texttt{applies\_to} & the rule's instances that the edit changes,
  given as values of the rule's constraint key, or \texttt{all}
  & the unbounded variables, given as values of the decision key,
  or \texttt{all}\\
\texttt{objective} & on the final row only: the optimal objective once every edit is applied & \\
\bottomrule
\end{tabularx}
\caption{Columns of the diagnosis relation returned by \diagnose. Each row is
one suggested edit; together, the edit rows form one set of edits to apply
jointly. For an infeasible query, a final \texttt{all edits} row reports the
objective once every edit is applied.}
\label{tab:diagnose-columns}
\end{table*}

For each case, we briefly review standard solver diagnostics, explain why they do not apply directly in \decidb, and describe the modifications needed to make them query-aware.

\paragraph{Case 1: Infeasibility}\label{sec:infeasible}
Standard solvers explain infeasibility using \emph{elastic relaxation}: they add non-negative variables called \textit{slacks} to constraints and minimize a penalty on those slacks. Nonzero slacks identify which constraints must be relaxed and by how much. \gb exposes this through \texttt{feasRelax}, but reusing this functionality directly in \decidb raises the following issues:
\begin{enumerate}[wide]
    \item A single \deciql constraint rule may generate many constraint instances. For example, the critical-region demand rule above generates one constraint instance per critical region, and hence one slack per instance. These MP \textit{row-level} slacks are less intuitive than a query-level repair such as \texttt{\when priority = `critical' \per regionID: sum(ship) \by (regionID) >= demand - slack}. However, mapping multiple, potentially different slacks to one value \texttt{slack} is not straightforward: taking the maximum may overstate the required change, while aggregating them may have no clear query-level meaning. Moreover, because elastic relaxation minimizes a penalty over all row-level slacks, it may concentrate the relaxations in a few constraint instances or distribute them across many, making the resulting query-level repair difficult to interpret.
    \item The solver does not distinguish between data-derived and user-specified bounds. For example, \texttt{sum(ship) \by (regionID) >= demand} and \texttt{sum(ship) \by (regionID) >= 500} are represented similarly because \decidb evaluates \texttt{demand} to a constant before constructing the MP. Yet these bounds may warrant different repairs: in some settings, relaxing a user-specified bound may be more appropriate than modifying a data-derived one.
\end{enumerate}

We adapt standard elastic relaxation in two ways. First, by default, all constraint instances generated from a constraint rule share one slack variable, so each relaxation maps directly back to a \textit{query-level} constraint rule. Second, \decidb prefers relaxing user-specified bounds over data-derived bounds. To enforce this preference, \decidb solves elastic programs in stages. It first minimizes slack on data-derived bounds while leaving slack on user-specified bounds unpenalized, pushing repairs toward the user-specified bounds. It then fixes the resulting data-derived bounds' slack values (if any) and minimizes the slack on user-specified bounds.

\begin{figure}[t]
\centering
\scriptsize
\providecommand{\diagheader}{%
  \textbf{\texttt{outcome}} & \textbf{\texttt{clause}} & \textbf{\texttt{repair}} &
  \textbf{\texttt{kind}} &
  \textbf{\texttt{applies\_to}} & \textbf{\texttt{objective}}\\}
\newcolumntype{T}{>{\ttfamily}l}
\newcolumntype{Y}{>{\raggedright\ttfamily\arraybackslash}X}
\newcolumntype{K}{>{\raggedright\ttfamily\arraybackslash}p{0.8cm}}
\setlength{\tabcolsep}{3pt}
\begin{tabularx}{\columnwidth}{@{}T Y Y K T T@{}}
\toprule
\diagheader
\midrule
infeasible & ship \sqlkw{between} 0 \sqlkw{and} capacity * open
  & ship \sqlkw{between} 0 \sqlkw{and} capacity * open + 25
  & add offset & all & \\
 & & & & & 24425\\
\bottomrule
\end{tabularx}
\caption{Output of \diagnose for the query of Figure~\ref{ex:relief},
unchanged, when the data make it infeasible: R2's \texttt{priority} is
\texttt{critical} (was \texttt{standard}) and T2's \texttt{capacity} is 250
(was 350). The diagnosis is a relation with one row per suggested edit
(Table~\ref{tab:diagnose-columns}); here a single edit suffices. The final
row reports the objective after the
whole set of edits is applied.}
\label{fig:diagnose-infeasible}
\Description{Diagnosis relation suggesting edits to repair an infeasible relief query.}
\end{figure}

Consider the infeasible scenario from earlier, in which \texttt{R2} becomes critical and
\texttt{T2}'s capacity drops to 250, leaving \texttt{R2}'s incoming routes 50 units short of its
demand. Figure~\ref{fig:diagnose-infeasible} shows the diagnosis. \diagnose
suggests adding 25 to the capacity bound of every route
(\texttt{ship \sqlkw{between} 0 \sqlkw{and} capacity * open + 25}); since both
routes into R2 gain 25 units, this closes the gap, and the optimal cost becomes
24,425 (final row). Because the bound is computed from stored data, the edit is
an offset rather than a changed literal (\texttt{kind} is \texttt{add offset}).
An alternative repair lowers R2's demand by 50 instead, which is also feasible
and even cheaper (24,200). \diagnose prefers the edit with the smaller slack, even though it may not be
the best repair, and it does not consider the objective when choosing. Finding
a minimal repair is itself hard in general~\cite{amaldi1995complexity};
refining this choice, for example by taking the objective into account, is
future work. As such, \diagnose points users to candidate repairs, but deciding how to resolve the
infeasibility remains a judgment call informed by domain knowledge.

\paragraph{Case 2: Unboundedness}\label{sec:unbounded}

\begin{figure}[t]
\centering
\scriptsize
\providecommand{\diagheader}{%
  \textbf{\texttt{outcome}} & \textbf{\texttt{clause}} & \textbf{\texttt{repair}} &
  \textbf{\texttt{kind}} &
  \textbf{\texttt{applies\_to}} & \textbf{\texttt{objective}}\\}
\newcolumntype{T}{>{\ttfamily}l}
\newcolumntype{Y}{>{\raggedright\ttfamily\arraybackslash}X}
\newcolumntype{K}{>{\raggedright\ttfamily\arraybackslash}p{0.8cm}}
\setlength{\tabcolsep}{3pt}
\begin{deciqlcode}
|\textcolor{orange}{\textbf{diagnose}}| |\textcolor{blue}{\textbf{select}}| routeID, regionID, ship
|\textcolor{orange}{\textbf{decide per}}| routeID: ship INT
|\textcolor{blue}{\textbf{from}}| Routes |\textcolor{blue}{\textbf{join}}| Regions |\textcolor{blue}{\textbf{using}}| (regionID)
|\textcolor{orange}{\textbf{such that}}|
    |\textcolor{orange}{\textbf{when}}| priority = 'critical' |\textcolor{orange}{\textbf{per}}| regionID:
        sum(ship) |\by| (regionID) >= demand
|\textcolor{orange}{\textbf{maximize}}| sum(ship);
\end{deciqlcode}
\par\smallskip
\begin{tabularx}{\columnwidth}{@{}T Y Y K T T@{}}
\toprule
\diagheader
\midrule
unbounded & \per routeID:\newline ship INT & \per routeID:\newline ship <= $\langle$\textit{cap}$\rangle$
  & add bound & all & \\
\bottomrule
\end{tabularx}
\caption{Output of \diagnose on an unbounded query. The diagnosis suggests a single edit:
adding an upper bound $\langle$\textit{cap}$\rangle$ on every route's
\texttt{ship}.}
\label{fig:diagnose-unbounded}
\Description{Diagnosis relation suggesting bounds to repair an unbounded query.}
\end{figure}

For linear programs of the form ``maximize $c^\top x$ s.t. $Ax\le b$'', standard solvers diagnose unboundedness using an \emph{unbounded ray}: a direction $d$ such that $Ad \le 0$ and $c^\top d > 0$. Moving along $d$ preserves feasibility while improving the objective indefinitely. The nonzero entries of $d$ identify the \emph{unbounded} decision variables, suggesting a repair such as adding upper or lower bounds.

\gb exposes this information through \texttt{UnbdRay}, but some solvers provide no equivalent, especially when integer decisions are present. \decidb therefore computes the ray independently. For MPs with integer decisions, it first relaxes integrality and analyzes the resulting LP. The ray then identifies which decision variables are unbounded and may need additional bounds. As for infeasible queries, \diagnose returns a diagnosis relation with one row
per suggested edit, here one row per unbounded decision; the right column of
Table~\ref{tab:diagnose-columns} defines its columns.

Consider the query in Figure~\ref{fig:diagnose-unbounded}, which maximizes
total shipments subject only to a demand requirement for critical regions.
That rule bounds shipments only from below, so every \texttt{ship} variable is
unbounded. The diagnosis has a single row: it points to the declaration of
\texttt{ship}, \texttt{\per routeID: ship INT}. Because that declaration
creates one \texttt{ship} variable per route, the suggested repair is a
per-route upper bound, \texttt{\per routeID: ship <= $\langle$\textit{cap}$\rangle$},
and \texttt{applies\_to} names the routes whose variables are unbounded: here
\texttt{all} of them. Had only T1 and T3 been unbounded, \texttt{applies\_to}
would read \texttt{T1, T3}. \texttt{objective} is blank because \decidb cannot
choose the bound $\langle$\textit{cap}$\rangle$, which depends on the
application, and no objective value exists until one is chosen.

\section{Conclusion}
We have presented \decidb, a database system that makes constrained optimization a
composable part of relational query processing, and \deciql, its SQL
extension for concisely specifying decisions, constraints, and objectives over data.
\decidb jointly processes relational computation and MP construction, uses relational
rewrites to avoid MP construction and solving when applicable, supports
multiple solver backends, and diagnoses infeasible and unbounded outcomes by identifying
relevant query clauses, decision variables, and candidate repairs.

\decidb is under active development. Planned extensions include richer
decision types and combinatorial constraints with additional solver adapters
(Section~\ref{sec:future}),
approximation-based execution for queries whose MPs are too large to solve
directly (Section~\ref{sec:optimizer-implementation}), relational
rewrites for more complex classes of optimization problems
(Section~\ref{sec:query-rewrites}), and parallel and out-of-core MP construction
(Section~\ref{sec:future-implementation}). These
directions aim to broaden the problems users can express, scale query execution,
and expand the cases that can be solved using relational operations alone.
The system is available at
\url{https://decidb.com}.

\section*{Acknowledgments}
We thank Muneeb Alvi and Sami Akouk for their contributions to the codebase.
This work was supported in part by NSF awards IIS-2615960 and
IIS-2615959, and by the NYUAD Center for Interacting Urban Networks
(CITIES), funded by Tamkeen under the NYUAD Research Institute
Award CG001.

\setlength{\textfloatsep}{\savedtextfloatsep}

\newcommand{\showDOI}[1]{\unskip}
\bibliographystyle{ACM-Reference-Format}
\bibliography{references}

\appendix

\section{Benchmark Queries}
\label{app:queries}

The rewrite experiment runs five queries over the TPC-H \texttt{partsupp} table,
with one decision per row. Scale factor $s$ gives $800{,}000 \cdot s$ decisions;
the sweep doubles $s$ from 0.125 to 256, or from 100K to 204.8M decisions.
Decision declarations omit \per and therefore default to \texttt{\per *}.
Variants with a per-group limit use an explicit \per key, while variants
with a global limit use \texttt{\per ()}; each reducer's \by key independently selects its rows.

\subsubsection*{Q1A: Fractional knapsack (grouped)}
\label{app:q1a}
Each part offer ships up to its available stock, and each part ships at most
5,000 units in total across its suppliers, while maximizing the total supply cost shipped.

\begin{deciqlcode}
|\textcolor{blue}{\textbf{select}}| ps_partkey, ps_suppkey, ps_supplycost, ship
|\decide| ship REAL
|\textcolor{blue}{\textbf{from}}| partsupp
|\textcolor{orange}{\textbf{such that}}|
    ship |\textcolor{blue}{\textbf{between}}| 0 |\textcolor{blue}{\textbf{and}}| ps_availqty |\textcolor{blue}{\textbf{and}}|
    |\per| ps_partkey: sum(ship) |\by| (ps_partkey) <= 5000
|\textcolor{orange}{\textbf{maximize}}| sum(ps_supplycost * ship);
\end{deciqlcode}

\subsubsection*{Q1B: Fractional knapsack (global)}
\label{app:q1b}
Take a fraction of each part offer, spending at most a tenth of the total supply
cost, to secure the most available stock.

\begin{deciqlcode}
|\textcolor{blue}{\textbf{select}}| ps_partkey, ps_suppkey, ps_availqty, ps_supplycost, ship
|\decide| ship REAL
|\textcolor{blue}{\textbf{from}}| partsupp
|\textcolor{orange}{\textbf{such that}}|
    ship |\textcolor{blue}{\textbf{between}}| 0 |\textcolor{blue}{\textbf{and}}| 1 |\textcolor{blue}{\textbf{and}}|
    |\per ()|: sum(ship * ps_supplycost) <= 0.1 * sum(ps_supplycost)
|\textcolor{orange}{\textbf{maximize}}| sum(ps_availqty * ship);
\end{deciqlcode}

\subsubsection*{Q2A: Top-$k$ selection (grouped)}
\label{app:q2a}
Each supplier fills at most two of its part offers, keeping the offers with the
most available stock.

\begin{deciqlcode}
|\textcolor{blue}{\textbf{select}}| ps_partkey, ps_suppkey, ps_availqty, pick
|\decide| pick BOOL
|\textcolor{blue}{\textbf{from}}| partsupp
|\textcolor{orange}{\textbf{such that}}|
    |\per| ps_suppkey: sum(pick) |\by| (ps_suppkey) <= 2
|\textcolor{orange}{\textbf{maximize}}| sum(ps_availqty * pick);
\end{deciqlcode}

\subsubsection*{Q2B: Top-$k$ selection (global)}
\label{app:q2b}
Keep the tenth of all part offers with the most available stock.

\begin{deciqlcode}
|\textcolor{blue}{\textbf{select}}| ps_partkey, ps_suppkey, ps_availqty, pick
|\decide| pick BOOL
|\textcolor{blue}{\textbf{from}}| partsupp
|\textcolor{orange}{\textbf{such that}}|
    |\per ()|: sum(pick) <= 0.1 * count(*)
|\textcolor{orange}{\textbf{maximize}}| sum(ps_availqty * pick);
\end{deciqlcode}

\subsubsection*{Q3: Separable decisions}
\label{app:q3}
Ship each part offer as close to 5,000 units as its available stock allows.

\begin{deciqlcode}
|\textcolor{blue}{\textbf{select}}| ps_partkey, ps_suppkey, ship
|\decide| ship REAL
|\textcolor{blue}{\textbf{from}}| partsupp
|\textcolor{orange}{\textbf{such that}}|
    ship |\textcolor{blue}{\textbf{between}}| 0 |\textcolor{blue}{\textbf{and}}| ps_availqty
|\textcolor{orange}{\textbf{minimize}}| sum(power(ship - 5000, 2));
\end{deciqlcode}

\section{Repair Query: ASTs, Extraction, and MP}\label{app:repair-query}

To illustrate how \decidb handles ordered expressions, this appendix follows the repair query (Figure~\ref{fig:meter-repair}) from its ASTs (Figure~\ref{fig:pressure-trees}) through extraction (Figure~\ref{fig:pressure-ops}) to the instantiated MP (Figure~\ref{fig:pressure-mp}), in which auxiliary variables encode the absolute differences between consecutive corrected readings and between
corrected and observed readings.

\begin{figure*}[!t]
\centering
\begin{tikzpicture}[x=1cm,y=1cm,
 rule/.style={font=\footnotesize\ttfamily,align=left,anchor=south},
 red/.style={draw=black,rounded corners=2pt,fill=white,
   align=center,font=\scriptsize\ttfamily,inner sep=2pt},
 root/.style={red,anchor=north},
 op/.style={draw=gray,circle,inner sep=1pt,font=\scriptsize\ttfamily},
 box/.style={draw=gray,rounded corners=1pt,font=\scriptsize\ttfamily,inner sep=2pt},
 leaf/.style={font=\scriptsize\ttfamily,inner sep=1pt},
 every path/.style={line width=.3pt}]
\node[rule] at (2.2,0)
 {corrected \textcolor{blue}{\textbf{between}} minP\\\textcolor{blue}{\textbf{and}} maxP};
\node[root] (a) at (2.2,-.25)
 {$N_{1}:\;\mathtt{AND}$ by ()};
\node[box] (ab) at (2.2,-1.6) {BETWEEN};
\node[leaf] (ac) at (1.2,-2.3) {corrected};
\node[leaf] (an) at (2.35,-2.3) {minP};
\node[leaf] (ax) at (3.3,-2.3) {maxP};
\draw (a)--(ab) (ab)--(ac) (ab)--(an) (ab)--(ax);
\node[rule] at (8.3,0)
 {abs(corrected - at(\textcolor{orange}{\textbf{previous}}: corrected)\\
  \ \ \ \ \textcolor{orange}{\textbf{over}} (timestamp \textcolor{orange}{\textbf{within}} gaugeID))\\
  \ \ \ \ <= maxStep};
\node[root] (b) at (8.3,-.25)
 {$N_{2}:\;\mathtt{AND}$ by ()};
\node[op]   (bc) at (8.3,-1.6) {$\leq$};
\node[box]  (ba) at (7.6,-2.3) {ABS};
\node[leaf] (bm) at (9.3,-2.3) {maxStep};
\node[op]   (bx) at (7.6,-3.05) {$-$};
\node[leaf] (bl) at (6.6,-3.85) {corrected};
\node[red]  (bo) at (8.75,-3.95)
 {$N_{2A}:\;\mathtt{AT}$ previous\\over (timestamp)\\within (gaugeID)};
\node[leaf] (bb) at (8.75,-5.05) {corrected};
\draw (b)--(bc) (bc)--(ba) (bc)--(bm) (ba)--(bx) (bx)--(bl) (bx)--(bo) (bo)--(bb);
\node[rule] at (14.3,0)
 {sum(abs(corrected - observed))};
\node[root] (d) at (14.3,-.25)
 {$N_{3}:\;\mathtt{UNIQUE}$ by ()};
\node[red]  (ds) at (14.3,-1.6)
 {$N_{3A}:\;\mathtt{SUM}$ by ()};
\node[box]  (da) at (14.3,-2.55) {ABS};
\node[op]   (dx) at (14.3,-3.25) {$-$};
\node[leaf] (dc) at (13.55,-3.95) {corrected};
\node[leaf] (do) at (15.05,-3.95) {observed};
\draw (d)--(ds) (ds)--(da) (da)--(dx) (dx)--(dc) (dx)--(do);
\end{tikzpicture}
\caption{ASTs for the two constraint rules and the objective of the
pressure-repair query in Figure~\ref{fig:meter-repair}. The ordered
expression $N_{2A}$ supplies each reading's previous corrected value within
its gauge.}
\label{fig:pressure-trees}
\Description{Pressure-repair abstract syntax trees.}
\end{figure*}
\begin{figure*}[t]
\centering
\newcommand{\mt}{\ensuremath{\mapsto}}
\begin{tikzpicture}[x=1cm,y=1cm,
  op/.style={draw=black!60,rounded corners=1.5pt,fill=white,inner sep=1.5pt,
    font=\scriptsize,minimum height=.42cm},
  proj/.style={op,minimum width=1.9cm,minimum height=1.05cm,inner ysep=4pt,align=center,
    font=\scriptsize\ttfamily},
  hash/.style={op,fill=gray!20,minimum width=1.9cm},
  mname/.style={font=\footnotesize,anchor=south,inner sep=1pt},
  mcont/.style={font=\scriptsize,anchor=south,inner sep=1pt},
  grp/.style={font=\scriptsize\itshape,text=black!55,anchor=south,inner sep=1pt},
  flow/.style={->,>=stealth},
  every path/.style={line width=.4pt}]
\def\ys{0}\def\yp{1.12}\def\yh{2.2}\def\ysort{2.85}\def\yn{3.3}\def\yc{3.72}
\node[op,fill=gray!20,minimum width=17.0cm,font=\sffamily\scriptsize]
  (scan) at (8.1,\ys) {\textbf{SCAN} of the columnar buffer, one vector at a time};
\foreach \x/\p/\h/\n/\c [count=\i from 0] in {
  0.6/{tid}/{tid}/{$\mathit{corrected}$}/{\begin{tabular}{@{}l@{}}\texttt{tid}\\$1\mt0,\ 2\mt1$\\$3\mt2,\ 4\mt3$\\$5\mt4,\ 6\mt5$\end{tabular}},
  3.5/{tid\\minP\\maxP}/{()}/{$M_{N_1}$}/{\begin{tabular}{@{}l@{}}\texttt{()}\,\mt\\$(1,8,20),\ (2,8,20)$\\$(3,8,20),\ (4,8,20)$\\$(5,50,70),\ (6,50,70)$\end{tabular}},
  7.4/{tid\\gaugeID\\timestamp\\maxStep}/{()}/{$M_{N_2}$}/{\begin{tabular}{@{}l@{}}\texttt{()}\,\mt\\$(1,\mathrm{G1},1,2),\ (2,\mathrm{G1},2,2)$\\$(3,\mathrm{G1},3,2),\ (4,\mathrm{G1},4,2)$\\$(5,\mathrm{G2},1,3),\ (6,\mathrm{G2},2,3)$\end{tabular}},
  10.4/{tid\\timestamp}/{gaugeID}/{$M_{N_{2A}}$}/{\begin{tabular}{@{}l@{\,}l@{}}$\mathrm{G1}\mt$&$(1,1),\ (2,2),$\\&$(3,3),\ (4,4)$\\$\mathrm{G2}\mt$&$(5,1),\ (6,2)$\end{tabular}},
  13.3/{()}/{()}/{$M_{N_3}$}/{\begin{tabular}{@{}l@{}}\texttt{()}\,\mt\,\texttt{()}\end{tabular}},
  15.75/{tid\\observed}/{()}/{$M_{N_{3A}}$}/{\begin{tabular}{@{}l@{}}\texttt{()}\,\mt\\$(1,10),\ (2,40)$\\$(3,11),\ (4,12)$\\$(5,60),\ (6,61)$\end{tabular}}}{
  \node[proj] (p\i) at (\x,\yp) {\p};
  \node[font=\scriptsize,anchor=north west,inner sep=1.5pt] at (p\i.north west) {$\pi$};
  \node[hash] (h\i) at (\x,\yh) {$H_{\texttt{\h}}$};
  \node[mname] (n\i) at (\x,\yn) {\n};
  \node[mcont] at (\x,\yc) {\c};
  \draw[flow] (scan.north -| p\i) -- (p\i);
  \draw[flow] (p\i) -- (h\i);
  \ifnum\i=3\else\draw[flow] (h\i) -- (n\i);\fi
}
\node[hash,fill=white,dashed] (sort) at (10.4,\ysort) {$\mathrm{SORT}_{\texttt{timestamp}}$};
\draw[flow] (h3) -- (sort);
\draw[flow] (sort) -- (n3);
\foreach \xx in {1.85,14.55}
  \draw[densely dotted,black!40] (\xx,.4) -- (\xx,5.2);
\node[grp] at (0.6,5.0) {decision};
\node[grp] at (8.2,5.0) {constraint rules};
\node[grp] at (15.75,5.0) {objective};
\node[anchor=north,inner sep=0pt,font=\scriptsize] (input) at (8.1,-.45) {%
\setlength{\tabcolsep}{6pt}\renewcommand{\arraystretch}{1.05}%
\begin{tabular}{@{}rlrrrrr@{}}
\toprule
\texttt{tid} & \texttt{gaugeID} & \texttt{timestamp} & \texttt{observed} & \texttt{minP} & \texttt{maxP} & \texttt{maxStep}\\
\midrule
1 & G1 & 1 & 10 & 8 & 20 & 2\\
2 & G1 & 2 & 40 & 8 & 20 & 2\\
3 & G1 & 3 & 11 & 8 & 20 & 2\\
4 & G1 & 4 & 12 & 8 & 20 & 2\\
5 & G2 & 1 & 60 & 50 & 70 & 3\\
6 & G2 & 2 & 61 & 50 & 70 & 3\\
\bottomrule
\end{tabular}};
\draw[flow] (input.north) -- (scan.south);
\end{tikzpicture}
\caption{Extraction for the pressure-repair query. At the bottom is the
buffered input relation, the join of \texttt{Readings} and
\texttt{PressureLimits}. Each vector passes through one branch per decision
and per AST node (labels as in Figure~\ref{fig:pressure-trees}); the query
has no \when predicates, so no branch has a selection. The decision
\texttt{corrected} has the default key, so its key and \texttt{tid} maps
coincide. The ordered expression $N_{2A}$ groups readings by gauge, and once
the scan has ended, a sort (dashed) orders each gauge's sequence by
\texttt{timestamp}. The numbers in
the decision map are the variable indices of Figure~\ref{fig:pressure-mp}.}
\label{fig:pressure-ops}
\Description{Pressure-repair extraction branches and keyed maps.}
\end{figure*}
\begin{figure*}[t]
\centering
\newcommand{\G}[1]{\mathrm{G#1}}
\newcommand{\cv}[2]{\mathit{cor}_{\G{#1},#2}}
\newcommand{\dv}[2]{d_{\G{#1},#2}}
\newcommand{\ev}[2]{e_{\G{#1},#2}}
\newcommand{\tagc}[1]{\textcolor{black!55}{\scriptsize #1}}
\footnotesize
\setlength{\tabcolsep}{3.2pt}
\begin{tabular*}{\textwidth}{@{\extracolsep{\fill}}l cccccc cccc cccccc@{}}
\toprule
\textbf{Index} & 0 & 1 & 2 & 3 & 4 & 5 & 6 & 7 & 8 & 9 & 10 & 11 & 12 & 13 & 14 & 15\\
\textbf{Variable} & $\cv11$ & $\cv12$ & $\cv13$ & $\cv14$ & $\cv21$ & $\cv22$
  & $\dv12$ & $\dv13$ & $\dv14$ & $\dv22$
  & $\ev11$ & $\ev12$ & $\ev13$ & $\ev14$ & $\ev21$ & $\ev22$\\
\textbf{Type} & real & real & real & real & real & real & real & real & real & real & real & real & real & real & real & real\\
\textbf{Lower} & 8 & 8 & 8 & 8 & 50 & 50 & 0 & 0 & 0 & 0 & 0 & 0 & 0 & 0 & 0 & 0\\
\textbf{Upper} & 20 & 20 & 20 & 20 & 70 & 70 & $\infty$ & $\infty$ & $\infty$ & $\infty$ & $\infty$ & $\infty$ & $\infty$ & $\infty$ & $\infty$ & $\infty$\\
\bottomrule
\end{tabular*}

\medskip
\renewcommand{\arraystretch}{1.15}
\begin{minipage}[t]{.44\textwidth}
\begin{tabular}[t]{@{}r@{\hspace{5pt}}|p{1.7cm} p{1.9cm} >{\centering\arraybackslash}p{.85cm} >{\raggedleft\arraybackslash}p{1.0cm}|@{}}
\multicolumn{1}{@{}r@{\hspace{5pt}}}{} & \multicolumn{4}{l}{\textbf{Objective} (min)}\\
\cline{2-5}
 & \textbf{Variables} & \multicolumn{3}{l|}{\textbf{Coefficients}}\\
\cline{2-5}
 & $10, \ldots, 15$ & \multicolumn{3}{l|}{$1, \ldots, 1$}\\
\cline{2-5}
\multicolumn{5}{c}{}\\[-6pt]
\multicolumn{1}{@{}r@{\hspace{5pt}}}{} & \multicolumn{4}{l}{\textbf{Constraints}}\\
\cline{2-5}
 & \textbf{Variables} & \textbf{Coefficients} & \textbf{Sense} & \textbf{Bound}\\
\cline{2-5}
\tagc{$N_2$\,G1,2} & 6 & 1 & $\leq$ & 2\\
\tagc{$N_2$\,G1,3} & 7 & 1 & $\leq$ & 2\\
\tagc{$N_2$\,G1,4} & 8 & 1 & $\leq$ & 2\\
\tagc{$N_2$\,G2,2} & 9 & 1 & $\leq$ & 3\\
\cline{2-5}
\end{tabular}
\end{minipage}\hfill
\begin{minipage}[t]{.52\textwidth}
\begin{tabular}[t]{@{}r@{\hspace{5pt}}|p{.75cm} p{1.3cm} p{1.45cm} p{1.85cm} >{\raggedleft\arraybackslash}p{1.4cm}|@{}}
\multicolumn{1}{@{}r@{\hspace{5pt}}}{} & \multicolumn{5}{l}{\textbf{Auxiliary links}}\\
\cline{2-6}
 & \textbf{Aux.} & \textbf{Function} & \textbf{Variables} & \textbf{Coefficients} & \textbf{Constant}\\
\cline{2-6}
\tagc{$N_2$\,G1,2} & 6 & abs & $1,\ 0$ & $1,\ -1$ & 0\\
\tagc{$N_2$\,G1,3} & 7 & abs & $2,\ 1$ & $1,\ -1$ & 0\\
\tagc{$N_2$\,G1,4} & 8 & abs & $3,\ 2$ & $1,\ -1$ & 0\\
\tagc{$N_2$\,G2,2} & 9 & abs & $5,\ 4$ & $1,\ -1$ & 0\\
\tagc{$N_{3A}$\,G1,1} & 10 & abs & $0$ & $1$ & $-10$\\
\tagc{$N_{3A}$\,G1,2} & 11 & abs & $1$ & $1$ & $-40$\\
\tagc{$N_{3A}$\,G1,3} & 12 & abs & $2$ & $1$ & $-11$\\
\tagc{$N_{3A}$\,G1,4} & 13 & abs & $3$ & $1$ & $-12$\\
\tagc{$N_{3A}$\,G2,1} & 14 & abs & $4$ & $1$ & $-60$\\
\tagc{$N_{3A}$\,G2,2} & 15 & abs & $5$ & $1$ & $-61$\\
\cline{2-6}
\end{tabular}
\end{minipage}
\caption{The pressure-repair query's MP after instantiation. Each
\texttt{abs} gets an auxiliary variable ($d$ for a change between readings,
$e$ for a correction), and an auxiliary link records it as the absolute
value of a linear expression: for example, $d_{\mathrm{G1},2} =
|\mathit{cor}_{\mathrm{G1},2} - \mathit{cor}_{\mathrm{G1},1}|$ and
$e_{\mathrm{G1},1} = |\mathit{cor}_{\mathrm{G1},1} - 10|$. The objective and
the change constraints then reference only auxiliary variables. The range
rule $N_1$ bounds single variables, so it becomes the variables' lower and
upper bounds. The first reading of each gauge has no predecessor, so $N_2$
yields no constraint for it. Gray tags name the node and the reading each
row comes from (Figure~\ref{fig:pressure-trees}).}
\label{fig:pressure-mp}
\Description{Instantiated pressure-repair mathematical program.}
\end{figure*}

\end{document}